\documentclass{article}

\usepackage{arxiv}

\usepackage[utf8]{inputenc} %
\usepackage[T1]{fontenc}    %
\usepackage{hyperref}       %
\usepackage{url}            %
\usepackage{booktabs}       %
\usepackage{amsfonts}       %
\usepackage{nicefrac}       %
\usepackage{microtype}      %
\usepackage{graphicx}
\usepackage[numbers]{natbib}
\usepackage{doi}
\usepackage{amsmath}
\usepackage{bm}
\usepackage{tikz}
\usetikzlibrary{arrows.meta,calc}
\usepackage{float}

\usepackage{subcaption}
\newsavebox{\fullpagecaptionbox}

\title{SuspensionNet: Inferring Hidden Concentration and Stress Fields with Physics-Informed Neural Networks}

\author{
	{Z. Leonardo Liu}\thanks{Correspondence} \\
	FAMU--FSU College of Engineering \\
	\texttt{leo.liu@eng.famu.fsu.edu} \\
	\And
    {Michael K. Davis III} \\
	FAMU--FSU College of Engineering\\
	\texttt{mkd21@fsu.edu} \\
	\And
    {Hugo A. Castillo S\'{a}nchez} \\
	FAMU--FSU College of Engineering \\
	\texttt{hc25o@fsu.edu} \\
    \And
	{Xiaopo Cheng} \\
	NVIDIA\\
	\texttt{xiaopoc@nvidia.com} \\
    \And
	{Like Li} \\
	University of Central Florida \\
	\texttt{like.li@ucf.edu} \\
    \And
	{Rekha R. Rao} \\
	Sandia National Laboratories\\
	\texttt{rrrao@sandia.gov} \\
}

\date{November 10, 2026}
\renewcommand{\shorttitle}{SuspensionNet: Inferring Hidden Concentration and Stress Fields}

\begin{document}
\maketitle

\begin{abstract}
The distribution of red blood cells alters the local viscosity of blood and its resistance to flow. Recovering unobserved cell concentration and particle stress from velocity measurements would help characterize the spatial variations in suspension rheology that underlie microvascular flow. We adopt a composite neural-network architecture whose velocity and concentration networks are jointly constrained by a modified suspension balance model to infer hematocrit and evaluate the associated constitutive particle stresses from sparse velocity observations. The model supplies suspension momentum, particle conservation, and stress--migration relations, with constitutive closures previously assessed against experimental and direct numerical blood-flow results. This formulation links observed flow kinematics to unobserved hematocrit and constitutive stress, and estimates migration parameters when concentration observations are also supplied. Across two channel heights and two discharge hematocrits, steady concentration errors are $0.30\%$--$5.28\%$ when local concentration is withheld. Joint velocity and concentration observations recover the wall-lift exponent with clean-data errors of $0.027\%$--$0.524\%$; a 60-run Gaussian-noise study retains sub-percent exponent errors at noise amplitudes up to $10\%$ of each observed field's signal standard deviation. We also examine transient flows, including pressure-ramp startup and pulsatile pressure driving. With the initial concentration prescribed, the method recovers concentration evolution from velocity observations with aggregate errors of $2.34\%$ and $1.89\%$, respectively. Moreover, the kinematic observations are used to recover mechanical and rheological quantities, including local viscosity and particle normal stress, through the adopted constitutive relations. The method provides a computational basis for developing rapid rheometry in miniaturized fluidic devices, where flow measurements could be used to infer hidden mechanical properties of complex fluids.
\end{abstract}


\section{Introduction}

Blood is a deformable suspension whose rheology depends on the spatial organization of red blood cells (RBCs). Local RBC volume fraction, or hematocrit, changes mixture viscosity and particle stress, while stress gradients and hydrodynamic interactions redistribute cells across the flow~\cite{secomb2017microcirculation,phillips1992migration,Nott1994,Morris1999,nott2011revisited}. This reciprocal coupling places blood-flow reconstruction within the broader physics of suspensions: concentration is an active transported field that modifies the motion through which the suspension is observed. Recovering hematocrit and stress from velocity observations connects measurable blood-flow kinematics to the organization and mechanical contribution of the suspended cells.

Suspension-balance descriptions express this reciprocal coupling through mixture momentum and particle conservation, with relative migration driven by particle-stress gradients~\cite{Nott1994,Morris1999,nott2011revisited,Dbouk2013,Miller2009,miller,Morris1998}. For deformable particles and cells, wall-induced lift supplies an additional migration mechanism. Castillo-S\'{a}nchez \textit{et al.}~\cite{castillosanchez2026} incorporated this contribution in the modified suspension balance model (MSBM) used here. These constitutive relations connect three quantities that are often examined separately: the observed mixture velocity, the distribution of suspended material, and the particle stress entering its transport. They also provide a physical route to estimating a migration parameter when both velocity and concentration are observed.

Physics-informed neural networks (PINNs) combine differentiable field representations with observations, governing equations, and auxiliary constraints in a common loss function~\cite{raissi2019}. Related approaches have inferred velocity and pressure from a transported passive scalar~\cite{raissi2020}, inferred flow from temperature~\cite{cai2021flow}, and addressed non-Newtonian constitutive behavior~\cite{mahmoudabadbozchelou}. Within suspension mechanics, Howard \textit{et al.}~\cite{howard2023} studied stress development and physics-informed learning of particle stresses in monodisperse and bidisperse Poiseuille flows. Here the concentration field participates in both rheology and migration, so its reconstruction requires the coupled momentum and particle balances. Conventional solvers provide forward solutions for suspension flows~\cite{Miller2009,miller,castillosanchez2026}; the neural formulation considered here assimilates observations while representing the coupled fields and their constitutive derivatives.

In microvascular blood flow, cellular organization influences flow resistance, near-wall depletion, and the transport of other suspended components~\cite{secomb2017microcirculation,fedosov2010cfl,aarts,liu2018nanoparticle,liu2019}. Blood-cell migration and near-wall depletion have been described through continuum and cell-scale approaches~\cite{qi2017theory,salame2026}. Our published MSBM study compared cell-free-layer thickness and the F\aa hr\ae us and F\aa hr\ae us--Lindqvist effects with theoretical, experimental, and direct numerical blood-flow results~\cite{castillosanchez2026}. That work supplies the stress, mobility, and lift closures for the present examples. PINN studies of hemodynamic reconstruction provide a complementary context~\cite{garay2024physics,arzani2021,bhargava2024,zhang2024}, with reviews discussing their applications and numerical challenges~\cite{akinwamide2026physics,kr2026systematic}.

We develop a computational reconstruction method using independent flow and particle networks coupled through the prescribed MSBM equations. The contribution is the use of concentration-dependent rheology and stress-driven migration to infer hidden particle organization from mixture-velocity observations, together with migration-parameter recovery under joint velocity and concentration observations. Steady blood-flow examples span two channel heights and two discharge hematocrits; repeated Gaussian perturbations quantify sensitivity of parameter recovery to measurement noise. Pressure-ramp startup and pulsatile forcing extend the reconstruction to evolving concentration and its associated mixture shear and particle normal stresses. Shared neural architecture, constraint-preserving trial maps, and intermittent loss recalibration represent the admissible fields and optimize the coupled balances. Stress is obtained constitutively from the reconstructed fields, without stress observations or a separate stress network.

The reported examples use rigid planar channels and RBC-calibrated constitutive inputs, with matched numerical ground truth. Particle volume fraction is the general reconstruction variable; hematocrit denotes that same quantity in the blood-flow application. All synthetic velocity observations represent volume-averaged mixture motion. Section~\ref{sec:methodology} presents the shared formulation, while Sec.~\ref{sec:results} specializes it to the blood-flow examples and reports the reconstructed concentration, migration parameter, and stresses. Sections~\ref{sec:limitations} and~\ref{sec:conclusions} develop the implications for suspension inference and its application to blood-flow characterization.

\section{Methodology}
\label{sec:methodology}

\subsection{Physical model}
\label{sec:methods}
\label{sec:ss1dchannel}
We formulate reconstruction in terms of mixture velocity, particle volume fraction, and constitutive particle stress. The published MSBM provides the physical constraints; setting lift to zero gives its conventional SBM limit. The governing balances apply to the suspension description, while stress, mobility, and lift closures specify the particle system. For the blood-flow application below, we use the closures and parameter conventions of our Physical Review Fluids paper~\cite{castillosanchez2026}, with particle volume fraction interpreted as local hematocrit. Following the adopted suspension-balance formulation, a neutrally buoyant suspension in the negligible-inertia limit satisfies
\begin{align}
\nabla\cdot\mathbf u&=0,\label{eq:cont2}\\
\nabla\cdot\boldsymbol\Sigma&=0,\label{eq:momentum2}\\
\partial_t\phi+\nabla\cdot(\phi\mathbf u+\mathbf j)&=0,
\label{eq:convection_diffusion}
\end{align}
where $\mathbf u$ is the volume-averaged mixture velocity, $\phi$ the particle volume fraction, and $\boldsymbol\Sigma=-p_f\mathbf I+2\mu_f\mathbf e+\boldsymbol\Sigma_p$ the total stress. Here $p_f$ is fluid pressure (Pa), $\mu_f$ solvent dynamic viscosity (Pa\,s), $\mathbf I$ the identity tensor, and $\mathbf e=(\nabla\mathbf u+\nabla\mathbf u^T)/2$ the strain-rate tensor (s$^{-1}$). Coordinates $x$ and $y$ are measured in meters, $t$ is time in seconds, $\mathbf u$ has units m\,s$^{-1}$, and both stress tensors have units Pa. The dimensionless fraction $\phi$ is particle volume divided by mixture volume; $\mathbf j$ is particle migration flux relative to the mixture, with units m\,s$^{-1}$. The vector $\mathbf j$ includes all migration components; $j_y$ is its transverse channel component, and $j_x$ contributes to streamwise particle discharge. The phase-flux identity is $\phi\mathbf u_p=\phi\mathbf u+\mathbf j$, where $\mathbf u_p$ is the particle-phase velocity wherever $\phi>0$. Particle-tracking and mixture velocities are therefore distinct observables; all synthetic velocity observations here represent $\mathbf u$. For the blood-flow application, RBC tracking corresponds to the particle-phase observable. In the adopted MSBM closure, the migration flux is
\begin{equation}
\mathbf j=\frac{2a^2}{9\mu_f}f(\phi)
\left[\nabla\cdot\boldsymbol\Sigma_p+\phi\mathbf L_\perp\right],
\label{eq:j2}
\end{equation}
with effective particle radius $a$, hindered-mobility function $f(\phi)$, particle stress $\boldsymbol\Sigma_p$, and wall-lift contribution $\mathbf L_\perp$ defined by the published closures~\cite{castillosanchez2026}. Setting $\mathbf L_\perp=0$ recovers the conventional SBM. The lift contribution depends on the dimensionless exponent $\beta$ and the dimensional lift convention and wall-distance prescription in the reference model.

The constitutive parameters used below are $\phi_m$, the dimensionless packing parameter at which the adopted viscosity law diverges; $K_n$, the dimensionless normal-viscosity coefficient; $\alpha$, the dimensionless hindered-mobility exponent; and $h_0$, a wall-distance regularization length (m). Their roles are specified by $\mu_r(\phi)=(1-\phi/\phi_m)^{-2}$, $\mu_n(\phi)=K_n(\phi/\phi_m)^2(1-\phi/\phi_m)^{-2}$, and $f(\phi)=(1-\phi/\phi_m)(1-\phi)^{\alpha-1}$, where $\mu_r$ and $\mu_n$ are dimensionless relative shear and normal viscosities. The dimensionless exponent $\beta$ describes the lift's wall-distance dependence, regularized using distance plus $h_0$. The force-density contribution $\mathbf L_\perp$ has units Pa\,m$^{-1}$. The suspension density $\rho$ has units kg\,m$^{-3}$, so $\mu_f/\rho$ is solvent kinematic viscosity (m$^2$\,s$^{-1}$). Numerical values are stated for each case rather than assumed common to all geometries. For the channel normal-stress closure, $\lambda_2$ and $\lambda_3$ are dimensionless transverse and spanwise anisotropy coefficients, with the streamwise coefficient normalized to one. The chosen $\phi_m=0.50$ is a constitutive parameter and trial-field bound, not a universal physiological limit on hematocrit.

The benchmarks assume rigid, parallel walls and streamwise-homogeneous fields, $\mathbf u=(u(y,t),0,0)$ and $\phi=\phi(y,t)$. Here $H$ denotes the full planar gap, not a cylindrical vessel diameter. Particle redistribution is transverse; streamwise homogeneity removes axial gradients from conservation even though $j_x$ still contributes to particle discharge. Under impermeable walls, the section-average particle volume fraction $\overline\phi=H^{-1}\int_0^H\phi\,dy$ is therefore conserved in the transient problems. This volume average is distinct from the particle-discharge fraction, called discharge hematocrit in the blood-flow application, which is weighted by particle flux.

For the present planar-channel benchmarks, we fix the numerical lift convention using a reference length $\ell_*=1\,\mathrm m$ and amplitude $f_{\mathrm{rv}}=1.2\,\mathrm{m^{-1}}$. With $y=0$ and $H$ at the two walls, the transverse contribution is
\begin{equation}
L_y=\frac{3\mu_f\dot\gamma}{4\pi}f_{\mathrm{rv}}
\left[\left(\frac{y+h_0}{\ell_*}\right)^{-\beta}
-\left(\frac{H-y+h_0}{\ell_*}\right)^{-\beta}\right].
\label{eq:channel_lift_convention}
\end{equation}
In these channels the local shear rate is $\dot\gamma=|\partial_yu|$. The nonlocal correction $\dot\gamma_{\mathrm{nl}}$ enters particle normal stress, not the lift shear; it is distinct from the wall-distance cutoff $h_0$. The fixed reference length makes the wall-distance powers dimensionless and reproduces the implemented SI numerical convention; it is not an inferred physical length. Lift-exponent estimation uses this fixed amplitude and length convention.

\subsection{Neural-network representation}
\label{sec:pinnarch}
We call the coupled neural framework SuspensionNet. After training for a given case, the networks and their trial maps provide continuous, differentiable surrogates for the reconstructed velocity and concentration fields. Constitutive stresses are evaluated from these fields and their derivatives using the prescribed closure relations.

\begin{figure}[p]
\centering
\begingroup
\definecolor{sbblue}{RGB}{57,102,157}
\definecolor{sbred}{RGB}{177,48,51}
\resizebox{\linewidth}{!}{%
\begin{tikzpicture}[x=.93cm,y=1cm,font=\normalsize,
 neuron/.style={circle,draw=black!60,fill=white,minimum size=6.5mm,inner sep=0pt},
 wire/.style={draw=black!25,line width=.4pt},
 arrow/.style={-{Stealth[length=2.3mm]},draw=black!70,line width=.8pt},
 box/.style={draw=black!55,rounded corners=3pt,fill=white,align=center,inner sep=4.5pt},
 law/.style={box,draw=sbblue!80,fill=sbblue!8,text width=6.4cm,minimum height=1.25cm},
 loss/.style={box,text width=6.6cm,minimum height=1.42cm},
 heading/.style={font=\bfseries\normalsize,text=black!75}]
\draw[rounded corners=10pt,draw=black!45] (-3.3,1.45) rectangle (20.5,-6.70);
\path[rounded corners=8pt,top color=black!3,bottom color=black!10] (-3.05,1.08) rectangle (10.55,-6.35);
\node[heading] at (4.5,1.85) {Neural field representation};
\node[heading] at (16.6,1.85) {Governing physics and constitutive laws};
\begin{scope}[yshift=-3.5mm]
\node[neuron,fill=black!12,minimum size=8.5mm] (xinput) at (-1.85,-.325) {$\mathbf x$};
\node[neuron,fill=black!12,minimum size=8.5mm] (tinput) at (-1.85,-3.325) {$t$};
\node[box,text width=1.25cm,minimum height=1.15cm] (inputu) at (.55,-.325)
 {Input features\\[4pt]$\mathcal E_u$};
\node[box,text width=1.25cm,minimum height=1.15cm] (inputp) at (.55,-3.325)
 {Input features\\[4pt]$\mathcal E_\phi$};
\foreach \coord in {xinput,tinput}{
 \foreach \feature in {inputu,inputp}{
  \draw[arrow,draw=black!40,line width=.5pt] (\coord.east) -- (\feature.west);
 }
}
\node[font=\footnotesize,align=center,text width=1.6cm] at (-1.65,-4.65) {Input layer};
\node[heading,text=sbblue] at (4.25,.85) {Flow network $\mathcal N_{\theta_u}$};
\node[heading,text=sbred] at (4.25,-2.15) {Particle network $\mathcal N_{\theta_\phi}$};
\foreach \net/\ya/\yb/\netcolor in {f/0.1/-0.75/sbblue,c/-2.9/-3.75/sbred}{
 \foreach \layer/\xx in {1/2.75,2/4.25,3/5.75}{
  \node[neuron,draw=\netcolor!80,fill=\netcolor!7] (\net\layer a) at (\xx,\ya) {$\sigma$};
  \node[neuron,draw=\netcolor!80,fill=\netcolor!7] (\net\layer b) at (\xx,\yb) {$\sigma$};
 }
 \foreach \j in {a,b}{
  \if\net f
   \draw[wire] (inputu.east) -- (\net1\j.west);
  \else
   \draw[wire] (inputp.east) -- (\net1\j.west);
  \fi
  \foreach \k in {a,b}{
   \draw[wire] (\net1\j.east) -- (\net2\k.west);
   \draw[wire] (\net2\j.east) -- (\net3\k.west);
  }
 }
}
\node[box,draw=sbblue,fill=sbblue!7,text width=1.25cm,minimum height=1.15cm] (Tu) at (7.4,-.325) {Trial map\\$\mathcal T_u(\mathcal C)$};
\node[box,draw=sbred,fill=sbred!7,text width=1.25cm,minimum height=1.15cm] (Tp) at (7.4,-3.325) {Trial map\\$\mathcal T_\phi(\mathcal C)$};
\foreach \j in {a,b}{
 \draw[wire] (f3\j.east) -- (Tu.west);
 \draw[wire] (c3\j.east) -- (Tp.west);
}
\node[neuron,minimum size=8.5mm] (u) at (9.25,-.325) {$\mathbf u$};
\node[neuron,minimum size=8.5mm] (phi) at (9.25,-3.325) {$\phi$};
\node[font=\footnotesize,align=center,text width=1.6cm] at (9.25,-4.65) {Output layer};
\draw[arrow] (Tu.east) -- (u.west);
\draw[arrow] (Tp.east) -- (phi.west);
\node[font=\footnotesize,align=center,text width=8cm] at (4.25,-4.95)
 {\textbf{Imposed:} no slip, concentration bounds;\\case-specific boundary/initial information\\[3pt]
  \textbf{Learned:} interior field shapes and trainable parameters};
\node[font=\footnotesize,align=center,text=black!75,inner sep=0pt,anchor=south east] at (10.25,0.42)
 {$\mathbf q_\theta=\mathcal T(\mathbf z,$\\[1pt]
 $\mathcal N_\theta[\mathcal E(\mathbf z)];\mathcal C)$};
\end{scope}
\foreach \name/\yy/\symbol in {opid/.275/\mathrm{Id},optime/-1.125/\partial_t,opgrad/-2.525/\nabla,opdiv/-3.925/\nabla\!\cdot}{
 \node[circle,draw=black!65,densely dotted,line width=1pt,fill=black!3,
 minimum size=9mm,inner sep=1pt,text=black!75] (\name) at (11.6,\yy) {$\symbol$};
}
\node[font=\footnotesize,align=center,text=black!75,text width=2.2cm] at (11.6,-5.2)
 {Automatic\\differentiation};
\foreach \field in {u,phi}{
 \foreach \op in {opid,optime,opgrad,opdiv}{
  \draw[arrow,draw=black!35,line width=.45pt] (\field.east) -- (\op.west);
 }
}
\node[law,minimum height=1.65cm] (stress) at (16.6,.15)
 {\textbf{Stress constitutive relations}\\[6pt]
 $\begin{aligned}
 \boldsymbol\Sigma&=-p_f\mathbf I+2\mu_f\mathbf e+\boldsymbol\Sigma_p,\\
 \mathbf e&=\tfrac12(\nabla\mathbf u+\nabla\mathbf u^T)
 \end{aligned}$};
\node[law,minimum height=1.25cm] (mom) at (16.6,-1.95)
 {\textbf{Mixture mass and momentum balances}\\[6pt]
 $\nabla\!\cdot\mathbf u=0,\qquad
 \nabla\!\cdot\boldsymbol\Sigma=\mathbf0$};
\node[law,minimum height=1.95cm] (transport) at (16.6,-4.45)
 {\textbf{Particle conservation and migration}\\[7pt]
 $\begin{aligned}
 &\partial_t\phi+\nabla\!\cdot(\phi\mathbf u+\mathbf j)=0,\\[8pt]
 &\mathbf j=\frac{2a^2}{9\mu_f}f(\phi)
 [\nabla\!\cdot\boldsymbol\Sigma_p+\phi\mathbf L_\perp]
 \end{aligned}$};
\foreach \eq in {stress,mom,transport}{
 \foreach \op/\offset in {opid/4.5mm,optime/1.5mm,opgrad/-1.5mm,opdiv/-4.5mm}{
  \draw[arrow,draw=black!40,line width=.5pt] (\op.east) -- ([yshift=\offset]\eq.west);
 }
}
\node[loss,fill=black!3] (bc) at (0.77,-8.00)
 {\textbf{Remaining physical constraints}\\[5pt]Symmetry, flux and integral balances\\[5pt]$\mathcal L_{\rm constraints}$};
\node[loss,draw=black!55,fill=black!3] (data) at (8.60,-8.00)
 {\textbf{Training observations}\\[5pt]Velocity; concentration for $\beta$ inference\\[5pt]$\mathcal L_{\rm data}$};
\node[loss,draw=black!55,fill=black!3] (physics) at (16.44,-8.00)
 {\textbf{Governing-equation loss}\\[5pt]Momentum and particle transport\\[5pt]$\mathcal L_{\rm physics}$};
\draw[arrow] (bc.north |- 0,-6.70) -- (bc.north);
\draw[arrow] (data.north |- 0,-6.70) -- (data.north);
\draw[arrow] (physics.north |- 0,-6.70) -- (physics.north);
\node[box,text width=15.5cm,minimum height=1.25cm] (total) at (8.60,-10.50)
 {{\large$\displaystyle\mathcal L=\sum_cw_c\mathcal L_c,\qquad
 \min_{\Theta}\mathcal L$}\\[7pt]
 Joint optimization of network, trial-map and inferred physical parameters};
\draw[arrow] (bc.south) -- (bc.south |- total.north);
\draw[arrow] (data.south) -- (data.south |- total.north);
\draw[arrow] (physics.south) -- (physics.south |- total.north);
\end{tikzpicture}%
}
\endgroup
\caption{Shared trial-function framework for coupled flow and particle networks. Blue and muted red distinguish the independent neural representations. The common map $\mathbf q_\theta=\mathcal T(\mathbf z,\mathcal N_\theta[\mathcal E(\mathbf z)];\mathcal C)$ combines learned outputs with known conditions $\mathcal C$: no slip and concentration bounds apply throughout, while boundary and initial information depend on the case. Zero wall concentration is a depletion prior in the steady and pulsatile cases; startup instead incorporates uniform initial concentration and allows wall concentration to evolve. Interior field shapes remain learned, and conditions satisfied exactly receive no repeated loss penalty. Gray operators act on the mapped fields; pale-blue blocks group constitutive stress, mixture balances, and particle conservation with migration. Stress is derived rather than independently learned. The startup auxiliary-flux output is omitted for clarity and specified in Sec.~\ref{sec:startup_design}. The optimized parameters $\Theta$ include network and trainable trial-map parameters, with $\beta$ inferred only in Fig.~\ref{fig:inv_beta_s}. Neuron counts are schematic; case-specific maps and retained losses are defined in Sec.~\ref{sec:benchmark_design}. The organization follows hidden fluid mechanics~\cite{raissi2020}.}
\label{fig:pinnarchitecture}
\end{figure}
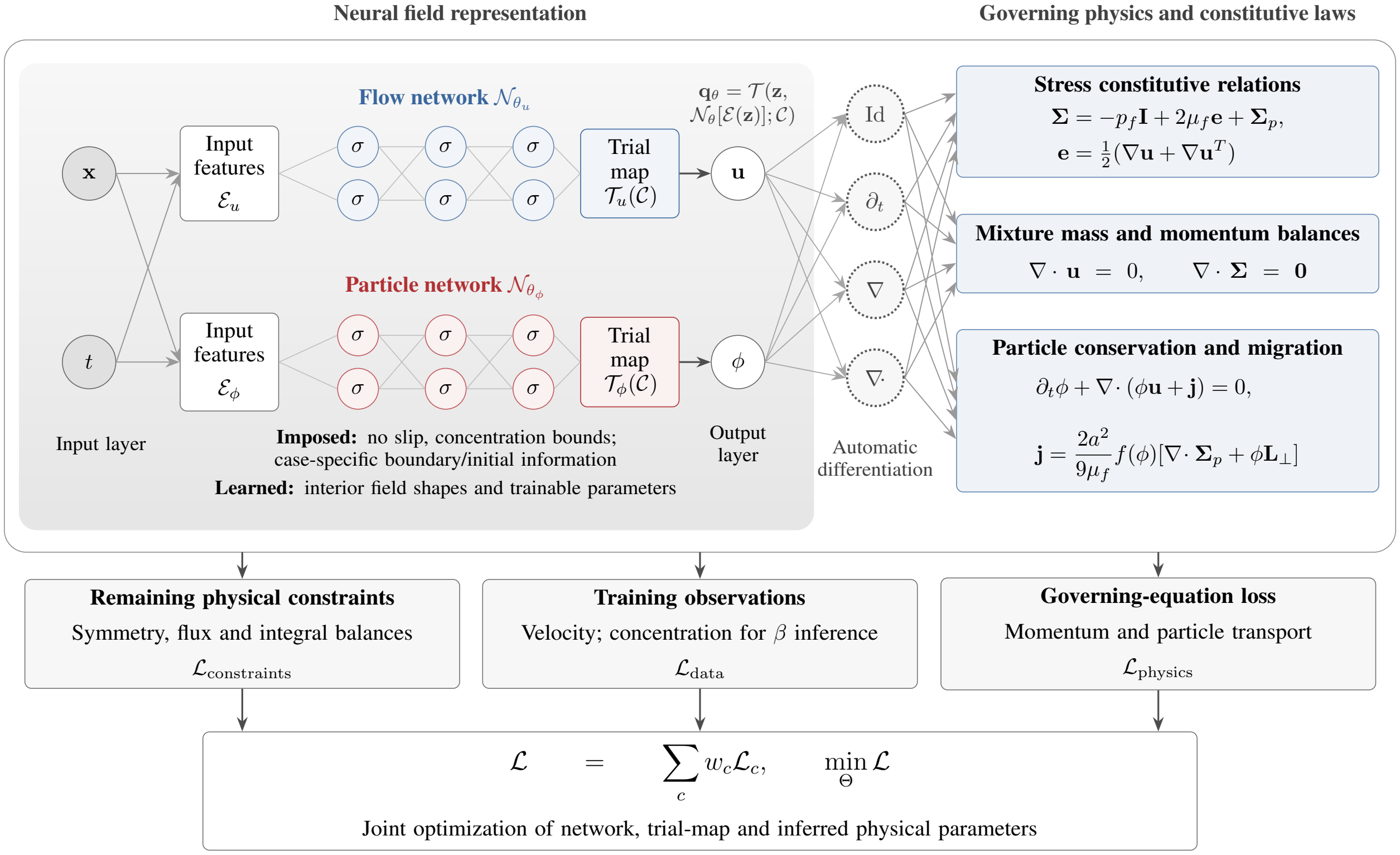

We represent mixture velocity and particle concentration with two independent fully connected networks, with disjoint parameters $\theta_u$ and $\theta_\phi$ and three hidden layers of 64 tanh neurons each (Fig.~\ref{fig:pinnarchitecture}). For either network, the dimensionless features $\mathbf h^{(0)}=\mathcal E(\mathbf z)$ pass through three hidden layers and a linear output layer,
\begin{equation}
\begin{aligned}
\mathbf h^{(\ell)}&=\tanh\!\left(\mathbf W^{(\ell)}\mathbf h^{(\ell-1)}+\mathbf b^{(\ell)}\right),\qquad \ell=1,2,3,\\
\mathcal N_\theta[\mathcal E(\mathbf z)]&=\mathbf W^{(4)}\mathbf h^{(3)}+\mathbf b^{(4)}.
\end{aligned}
\label{eq:network_layers}
\end{equation}
Here $\mathbf h^{(\ell)}\in\mathbb R^{64}$ are hidden activations, $\tanh$ acts componentwise, and $\theta$ collects the weight matrices $\mathbf W^{(\ell)}$ and bias vectors $\mathbf b^{(\ell)}$ for $\ell=1,\ldots,4$. The flow and particle networks have separate parameter sets; their output dimensions depend on the represented fields. A shared trial-function construction then maps these raw outputs to physical fields,
\begin{equation}
\mathbf q_\theta(\mathbf z)=\mathcal T\!\left(\mathbf z,\mathcal N_\theta[\mathcal E(\mathbf z)];\mathcal C\right).
\label{eq:shared_trial_framework}
\end{equation}
The layer definition and trial map apply separately to the two networks. The symbol $\mathbf q_\theta$ denotes the corresponding field output: velocity for the flow network, or concentration together with an auxiliary migration-flux output in the mixed startup representation. Here $\mathbf z$ denotes the physical coordinates and, when required, time; $\mathcal E$ is the feature map; and $\mathcal C$ specifies the known boundary and initial information incorporated into $\mathcal T$. The trial map supplies dimensional scaling and concentration bounds, together with the conditions chosen for exact enforcement. The network represents the remaining field dependence. Following established neural trial-function approaches~\cite{lagaris1998,sukumar2022}, the case-specific maps in Sec.~\ref{sec:results} specialize Eq.~(\ref{eq:shared_trial_framework}) within the shared architecture. We use $\operatorname{sigmoid}(q)=(1+e^{-q})^{-1}$ and $\operatorname{softplus}(q)=\log(1+e^q)$ to construct bounded concentration fields. The upper bound $\phi_m$ belongs to the adopted constitutive model.

The trial maps distinguish prescribed information from quantities to be reconstructed. All cases impose no slip exactly. The steady and pulsatile maps additionally impose zero wall concentration as a depletion prior; impermeability alone does not require this value. Startup instead imposes a uniform initial concentration, including at the walls, and permits wall concentration to evolve. The transient maps incorporate the known initial fields and exact centre velocity symmetry, while steady field symmetry is enforced through losses. Within this shared framework, the networks learn the subsequent interior concentration profile, depletion-zone thickness, and velocity field; constitutive evaluation then yields stress. Conditions not satisfied identically, including the applicable conservation, symmetry, and constitutive-consistency constraints, remain in the loss function.

Steady networks receive the signed transverse coordinate and share one learned wall-factor family across all four channel configurations. Transient networks receive reflected spatial coordinates and logarithmic time; the pulsatile case additionally receives the prescribed sine and cosine pressure phase. These deterministic features encode coordinates and the prescribed forcing phase. Table~\ref{tab:model-classifications} summarizes input and output dimensions and parameter counts. The startup particle network additionally outputs migration flux, coupled to velocity and concentration through a constitutive-consistency loss. The two networks interact through the physical losses, and pressure is eliminated using the prescribed driving and transverse stress balance. Automatic differentiation acts on the full composite map, including coordinate scaling and trial transformations, with the specified one-sided centre limit for reflected half-channel derivatives. Stress is calculated constitutively from the physical fields rather than represented by another network.

\subsection{Physics-informed loss function}
\label{sec:loss_handling}
The loss groups governing balances, auxiliary physical constraints, and observations:
\begin{equation}
\mathcal L=\mathcal L_{\mathrm{physics}}+
\mathcal L_{\mathrm{constraints}}+\mathcal L_{\mathrm{data}}
=\sum_{i\in\mathcal I}w_i\mathcal L_i.
\label{eq:L_total}
\end{equation}
Here $\mathcal I$ contains the retained normalized component losses and $w_i$ are scalar training coefficients. The three categories denote their respective weighted component sums; no additional category multipliers are applied. A component is a mean square of its normalized residual, with equal-point or fixed quadrature averaging as specified for each study in Sec.~\ref{sec:results}. This notation separates spatial integration weights from the coefficients recalibrated during optimization. For the quadrature-weighted transient components, we use
\begin{equation}
\mathcal L_i=\frac1{N_t}\sum_{k=1}^{N_t}
\frac{\sum_j\omega_j r_i(z_j,t_k)^2}{\sum_j\omega_j},
\label{eq:spatial_mean}
\end{equation}
where $r_i$ is the normalized component residual, $N_t=8$ the sampled times per update, and $\omega_j$ the fixed spatial quadrature weights. Equal-point components use the same mean with unit spatial weights; the grids and the choice of averaging are specified for each case.

\paragraph{Governing balances.}
We define $R_{\mathrm{inc}}$, $\mathbf R_{\mathrm{mom}}$, and $R_{\mathrm{tr}}$ as the left-hand sides of Eqs.~(\ref{eq:cont2})--(\ref{eq:convection_diffusion}), evaluated on the neural fields. These balances define the residual families; their case-specific differential or integrated forms contribute the physics components,
\begin{equation}
\mathcal L_{\mathrm{physics}}=w_{\mathrm{inc}}\mathcal L_{\mathrm{inc}}+w_{\mathrm{mom}}\mathcal L_{\mathrm{mom}}+w_{\mathrm{tr}}\mathcal L_{\mathrm{tr}}+w_{\mathrm{const}}\mathcal L_{\mathrm{const}}.
\label{eq:L_physics}
\end{equation} In the mixed startup formulation, a constitutive-consistency component additionally enforces agreement between the auxiliary flux and Eq.~(\ref{eq:j2}). Incompressibility is satisfied identically for fully developed channel velocity. Transverse momentum is eliminated by normal-stress balance. Steady training uses the differential streamwise momentum residual and the particle-conservation first integral $j_y=0$. Transient training instead uses centre-integrated momentum and particle conservation, retaining concentration accumulation. The case-dependent residuals and scales accompany the corresponding studies in Sec.~\ref{sec:results}.

\paragraph{Boundary, initial, and integral constraints.}
The physical problems prescribe no slip and zero normal particle flux at the walls, with symmetry and initial-state information as specified. No separate pointwise penalties are added for hard velocity or concentration values; flux and integral components use the endpoint and time averages stated for each case. In particular, wall depletion in the steady and pulsatile cases is a prescribed concentration prior, whereas the uniform-start case allows wall concentration to evolve. The remaining constraint losses enforce steady field symmetry and particle discharge, or transient boundary flux and section inventory as applicable. The concentration profiles are described as depletion zones; no threshold-based cell-free-layer thickness is extracted.

The particle-discharge fraction, or discharge hematocrit for blood, is the ratio of total particle flux to mixture flow through a section, including migration relative to the mixture. Its normalized loss is $\mathcal L_D=[(\phi_D-\phi_D^{\mathrm{target}})/\phi_D^{\mathrm{target}}]^2$, with the implemented channel expression given in Eq.~(\ref{eq:steady_total_discharge}). Transient cases instead constrain section inventory and impose no steady-discharge or mean-flow constraint. Their implemented inventory component is one half of the sampled-time mean square of the relative inventory residual, because it is averaged with an exactly satisfied initial-inventory term; this fixed prefactor is included before coefficient recalibration. Each integral constraint contributes once to Eq.~(\ref{eq:L_total}).

\paragraph{Observations.}
Velocity observations enter every reconstruction. Pointwise concentration-data losses are used only for lift-exponent estimation; the transient initial concentration is supplied separately through the trial maps. Each observed field contributes the mean squared discrepancy $(q_\theta-q^{\mathrm{data}})^2/s_q^2$ at its $N_d$ supplied locations. We use $s_u=U_{\mathrm{ref}}$ and $s_\phi=\phi_D^{\mathrm{target}}$ for steady concentration observations. The weighted component sum forms $\mathcal L_{\mathrm{data}}$. Field errors are evaluated against the clean reference on a separate dense grid; for parameter estimation, both fields are observed at the stated training locations.

\subsection{Sampling, training, and evaluation}
\label{sec:training}

\paragraph{Learning tasks and data.}
\label{sec:syn_data}
The prescribed-parameter steady study reconstructs local concentration from velocity data with forcing, constitutive parameters, and total-discharge hematocrit supplied. The parameter-estimation study additionally observes concentration and treats $\beta$ as unknown. Both transient studies use velocity observations, known initial concentration, and prescribed forcing and constitutive inputs; they are data-assisted state reconstructions with specified forward reference problems. Here transient refers to particle redistribution and the associated instantaneous Stokes response; fluid acceleration is not included. The corresponding physical setups, observation sets, and trial maps are specified alongside their results in Sec.~\ref{sec:results}.

Ground truth consists of matched numerical MSBM solutions computed with SciPy~\cite{virtanen2020scipy}. Steady boundary-value solutions are checked by tolerance refinement, independent initial guesses, and shooting; transient finite-volume solutions are checked by spatial refinement and independent stiff integrators. These references test reconstruction under the adopted MSBM closures, whose prior physical assessment is reported in~\cite{castillosanchez2026}. Observation, physics-collocation, and independent evaluation grids are distinguished below. Spatial collocation is fixed and transient times are resampled, without residual-based refinement. Each transient update draws four times uniformly in $\log t$ on $[10^{-5},5]\,\mathrm s$ and four uniformly on $[0,5]\,\mathrm s$, with sampled times clipped below at $10^{-5}\,\mathrm s$. The time sampler uses seed 1.

\paragraph{Optimization.}
All cases use SOAP~\cite{vyas2024soap,wang2025alignment} at constant learning rate $3\times10^{-3}$ for 10,000 updates from fresh seed-0 initialization. Motivated by gradient-based PINN balancing~\cite{wang2021gradients,wang2023guide}, we initialize component coefficients at one and recalibrate them after updates $k_s\in\{2500,5000,7500\}$. For each balanced component $i$,
\begin{equation}
w_i^{(s)}=\frac{\left\|\nabla_{\Theta}\mathcal L_{\mathrm{tr}}(\Theta_{k_s})\right\|_2}{\max\!\left(\left\|\nabla_{\Theta}\mathcal L_i(\Theta_{k_s})\right\|_2,10^{-30}\right)},
\label{eq:piecewise_gradient_weights}
\end{equation}
where $\Theta$ contains the network parameters and any trainable wall-mixture logit or lift exponent. Transport anchors the ratios, $w_{\mathrm{tr}}=1$. Steady symmetry coefficients remain one; all five components of each transient case are balanced. Coefficients are unclipped, with no velocity-data floor, and are held fixed between events. Calibration uses the training grids and observations; transient times are fixed as listed with each case, without advancing the random sampler. SOAP moments and preconditioners are retained. The steady wall-mixture coefficient starts at $0.5$ and inferred $\beta$ at $1.0$. Training uses 32-bit CPU arithmetic and independent double-precision audits; one epoch denotes one optimizer update.

This procedure recalibrates fixed coefficients rather than training SA-PINN pointwise weights by gradient ascent~\cite{mcclenny2023}. It balances selected gradient norms at each event, without requiring equal loss values or subsequent componentwise decrease. We plot raw normalized components separately from the weighted loss. Spatial quadrature and the steady discharge rule are specified with each benchmark.

\paragraph{Evaluation.}
We report relative field errors as the $L_2$ norm of prediction minus reference divided by the reference norm, expressed as a percentage. Steady norms use trapezoidal integration on 16,002 uniformly spaced full-channel points. Transient sampled norms use unweighted sums over saved coordinates and are reported separately from physical-time-integrated errors because the saved time grid is nonuniform. Lift-exponent error is $100|\beta_\theta-\beta_{\rm ref}|/|\beta_{\rm ref}|$, where $\beta_{\rm ref}$ is the generating value. Reference refinement, field errors, and conservation are assessed independently. All neural results are final 10,000-update iterates. The steady errors reported here use independent dense-grid evaluation and can differ from errors saved on the training grid. Parameter-recovery results use fixed lift amplitude and remaining constitutive inputs. The Gaussian-noise study varies observations at fixed network initialization.

\begin{table}[htbp]
\centering
\small
\caption{Network and sampling summary. Every network has three 64-neuron tanh hidden layers. Input counts are given as flow/particle and output counts as flow/particle; field-network parameter counts exclude the steady wall-mixture logit and inferred $\beta$. Each transient update uses 257 spatial points at eight sampled times. All runs use the common 10,000-update protocol in Sec.~\ref{sec:training}.}
\label{tab:model-classifications}
\setlength{\tabcolsep}{5pt}
\begin{tabular}{@{}lrrrr@{}}
\toprule
Case & Inputs & Outputs & Parameters & Physics samples\\
\midrule
Steady, fixed $\beta$ & 1/1 & 1/1 & 17,026 & 403\\
Steady, inferred $\beta$ & 1/1 & 1/1 & 17,026 & 403\\
Startup, mixed flux & 2/2 & 1/2 & 17,219 & $257\times8$\\
Pulsatile & 4/4 & 1/1 & 17,410 & $257\times8$\\
\bottomrule
\end{tabular}
\end{table}

\subsection{Stress reconstruction}
\label{sec:stress_evaluation}
We evaluate stress as a constitutive quantity derived from learned velocity and concentration, without stress observations or a separate stress network. In Fig.~\ref{fig:inv_beta_s}, these stresses couple the observed fields to the inferred lift exponent through momentum and migration balance; explicit stress-profile comparisons are not shown there. Figures~\ref{fig:transient} and~\ref{fig:pulsatile} additionally compare reconstructed stress maps with ground truth. The two displayed channel components are
\begin{equation}
\Sigma_{xy}=\mu_f\mu_r(\phi)\partial_yu,\qquad
\Sigma_{p,yy}=-\mu_f\lambda_2\mu_n(\phi)
\bigl(|\partial_yu|+\dot\gamma_{\mathrm{nl}}(t)\bigr).
\label{eq:displayed_stresses}
\end{equation}
For an exactly balanced, symmetric planar solution, $\Sigma_{xy}=G(t)(H/2-y)$, where $G=-\partial_xp>0$. With prescribed forcing, the shear-stress comparison therefore checks momentum balance and velocity derivatives; it is not an independently unidentified stress field. We write the compressive magnitude as $\Pi_p=-\Sigma_{p,yy}\geq0$. Its transverse contribution to migration is $-\partial_y\Pi_p$, combined with $\phi L_y$ in Eq.~(\ref{eq:j2}); a large stress magnitude alone does not specify the migration direction. This is a continuum particle-phase stress, not a single-cell membrane stress or fluid pressure.

Both reference and neural stress maps in Figs.~\ref{fig:transient} and~\ref{fig:pulsatile} use second-order finite differences of the saved velocity fields on the common spatial grid, with the run-specific nonlocal correction. Throughout Figs.~\ref{fig:transient} and~\ref{fig:pulsatile}, velocity uses a blue sequential palette, concentration a yellow--orange--red sequential palette, signed shear stress a zero-centred purple--green palette, and particle normal stress a purple sequential palette with darker shades indicating greater compressive magnitude. All signed differences use a common blue--white--red palette centred at zero, with blue indicating negative and red positive reference-minus-PINN values. Paired reference and PINN maps share colour limits; numerical limits remain specific to the quantity and case. The pulsatile normal-stress limits are restricted to resolve bulk patterns, with colour-bar extensions indicating saturated extrema. These visualizations compare stresses calculated from the reconstructed and reference fields using the same spatial differentiation rule.

Steady discharge is evaluated using refined direct-flux integration. Transient section inventory and mean flow are evaluated using 1,024-node Gauss--Legendre quadrature at exported times.

\section{Numerical results}
\label{sec:results}
\label{sec:benchmark_design}
We specialize the suspension formulation to blood-flow examples using the RBC-calibrated MSBM closures. Here $\phi$ denotes hematocrit, and the suspended particles represent cells at the continuum scale. The steady reconstructions resolve the coupling between concentration, rheology, and migration across confinement and loading, while the transient reconstructions follow the formation and cyclic modulation of concentration and particle-stress distributions. Matched numerical MSBM solutions provide the reference fields for evaluation. Local concentration is withheld in the prescribed-parameter steady reconstruction and at positive times in the transient reconstructions. The lift-exponent studies supply both velocity and concentration observations. All cases use the shared architecture and optimization protocol in Sec.~\ref{sec:training}. 

\subsection{Steady concentration reconstruction and lift-parameter estimation}
\label{sec:invprob1}
At steady state, the hematocrit profile reflects the balance between particle-stress gradients and wall lift, while its rheological signature appears in the velocity profile. This coupling supports hidden-field reconstruction when migration parameters are known and parameter estimation when both fields are observed.

\subsubsection{Concentration reconstruction with prescribed parameters}
\label{sec:steady_design}
Recovering hematocrit from velocity requires resolving the cellular segregation encoded by concentration-dependent viscosity. We consider two channel heights and two discharge hematocrits to examine this inference across confinement and loading, with constitutive parameters prescribed and local concentration withheld. The common training policy and matched physical inputs isolate differences associated with these four configurations.

The two-by-two design combines full channel heights $H=25$ and $50\,\mu\mathrm m$ with prescribed total-discharge hematocrits $\phi_D^{\mathrm{target}}=0.15$ and $0.30$. All other constitutive inputs are fixed: $\beta_{\rm ref}=1.20$, $h_0=10^{-12}\,\mathrm m$, $\mu_f=0.0013\,\mathrm{Pa\,s}$, $\rho=1000\,\mathrm{kg\,m^{-3}}$, $a=2.82\,\mu\mathrm m$, $\phi_m=0.50$, $K_n=0.75$, $\alpha=4$, and normal-stress anisotropy coefficients $\lambda_2=0.8$ and $\lambda_3=0.5$. The effective RBC radius and $h_0$ follow the MSBM parameter convention~\cite{castillosanchez2026}; the latter is not interpreted as an independently measured cell--wall separation. The fixed lift amplitude is $f_{\mathrm{rv}}=1.2\,\mathrm{m^{-1}}$ in the SI convention of Eq.~(\ref{eq:channel_lift_convention}), used identically in the reference and PINN.

\begin{table}[htbp]
\centering
\small
\caption{Controlled channel configurations used in both Figures~\ref{fig:inv_cfl_s} and~\ref{fig:inv_beta_s}. $H$ is full channel height, $\phi_D^{\mathrm{target}}$ is the prescribed total particle-discharge fraction including streamwise migration, and $U_{\mathrm{ref}}$ is a prescribed normalization scale rather than the actual blood-flow maximum. All cases use $h_0=10^{-12}\,\mathrm m$ and generating $\beta=1.20$.}
\label{tab:steady-four-cases}
\begin{tabular}{@{}crrrrr@{}}
\toprule
Case & $H$ ($\mu$m) & $\phi_D^{\mathrm{target}}$ & $-\partial_xp$ (Pa/m) & $U_{\mathrm{ref}}$ (mm/s) & $a/H$\\
\midrule
1 & 25 & 0.15 & 104000 & 6.25 & 0.1128\\
2 & 25 & 0.30 & 104000 & 6.25 & 0.1128\\
3 & 50 & 0.15 & 52000 & 12.50 & 0.0564\\
4 & 50 & 0.30 & 52000 & 12.50 & 0.0564\\
\bottomrule
\end{tabular}
\end{table}

Pressure driving is selected using a common nominal solvent wall-shear rate $\dot\gamma_{\mathrm{ref}}=1000\,\mathrm{s^{-1}}$ through $-\partial_xp=2\mu_f\dot\gamma_{\mathrm{ref}}/H$ and $U_{\mathrm{ref}}=\dot\gamma_{\mathrm{ref}}H/4$. These expressions prescribe the forcing and normalization, not the resulting suspension velocity. The constant nonlocal shear contribution uses the half-gap convention $aU_{\mathrm{ref}}/(H/2)^2$, giving $112.8$ and $56.4\,\mathrm{s^{-1}}$ for the two heights. Ground truth uses the same physical inputs and discharge target, with the independent checks described in Sec.~\ref{sec:syn_data}. For the prescribed-parameter study, all four runs assimilate reference velocity at the same 62 normalized cross-channel positions; reference concentration is reserved for evaluation. Thus ``velocity-only'' denotes the supplied local field observations; the pressure gradient and total-discharge hematocrit remain prescribed physical information. The parameter-estimation study supplies both fields at these same positions.

For steady fully developed flow, particle conservation reduces to $\partial_y j_y=0$, and wall impermeability selects the first integral $j_y=0$. Training therefore penalizes the transverse flux directly. Transverse mixture momentum is eliminated using $p_f(x,y)=p_0+(\partial_xp)x+\Sigma_{p,yy}(y)$, where $p_0$ is an arbitrary pressure reference. This construction satisfies the normal-stress balance and leaves no independent pressure network or nontrivial transverse-momentum residual. Streamwise migration remains in the particle-discharge constraint,
\begin{equation}
\phi_D=\frac{\int_0^H[\phi(y)u(y)+j_x(y)]\,dy}{\int_0^H u(y)\,dy},
\label{eq:steady_total_discharge}
\end{equation}
where $j_x$ is particle migration relative to the mixture. This definition includes streamwise migration and follows the particle-flux balance. The targets in Table~\ref{tab:steady-four-cases} define the reference problems directly.

\begin{figure}[p]
\centering
\includegraphics[width=\textwidth,height=0.80\textheight,keepaspectratio]{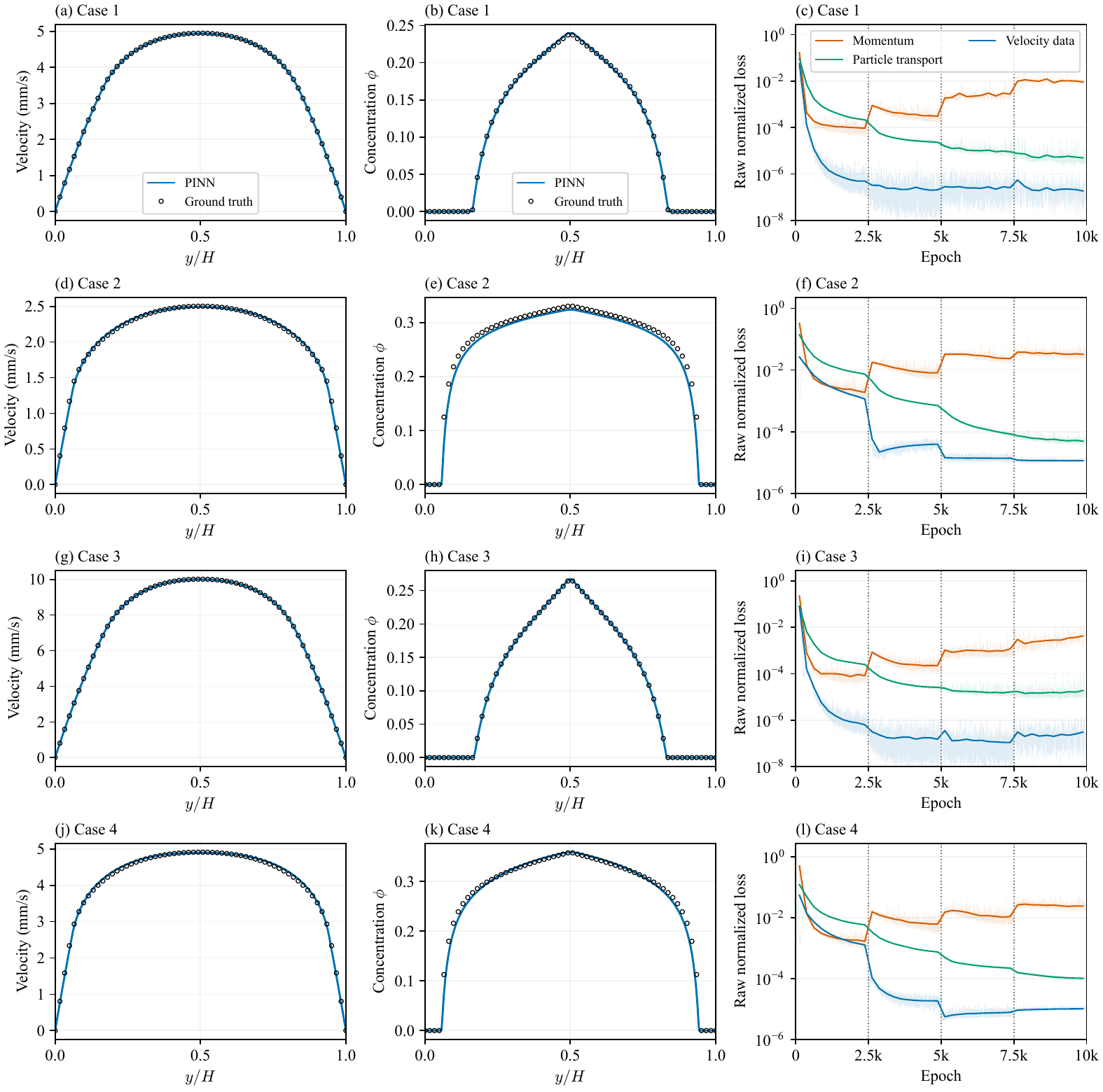}
\caption{Concentration reconstruction with prescribed $\beta=1.20$. Rows (a--c), (d--f), (g--i), and (j--l) are cases 1--4. Each row shows velocity, concentration, and the raw normalized loss. Blue curves are the PINN and open circles are the ground truth. Only the 62 velocity samples are observations. The loss panels show momentum, particle transport, and velocity data: faint traces are individual updates and solid curves are 250-update averages. Dotted lines mark coefficient recalibrations. An increasing curve is a larger normalized residual. Training coefficients are omitted. }
\label{fig:inv_cfl_s}
\end{figure}

For the steady instances of Eq.~(\ref{eq:shared_trial_framework}), the trial maps act on independent scalar network outputs as
\begin{equation}
\begin{aligned}
\frac{u_\theta}{U_{\mathrm{ref}}}&=(1-z^2)\mathcal N_{\theta_u}(z),\\
\phi_\theta&=\phi_m\left\{1-\exp\left[-w(z)\operatorname{softplus}(\mathcal N_{\theta_\phi}(z))\right]\right\},
\end{aligned}
\label{eq:steady_separate_trials}
\end{equation}
where $z=2y/H-1$ and $\operatorname{softplus}(q)=\log(1+e^q)$. The prescribed-parameter and joint-exponent reconstructions in Figs.~\ref{fig:inv_cfl_s} and~\ref{fig:inv_beta_s} use a learned wall-factor mixture,
\begin{equation}
s(z)=1-z^2,\qquad
w(z)=\alpha_{\mathrm w}s(z)+(1-\alpha_{\mathrm w})s(z)^2,\qquad
\alpha_{\mathrm w}=\operatorname{sigmoid}(a_{\mathrm w}).
\label{eq:wall_mixture}
\end{equation}
The scalar $a_{\mathrm w}$ is optimized jointly with the network parameters and is initialized at zero, so $\alpha_{\mathrm w}=0.5$ in every case. This coefficient is a numerical trial-function parameter, distinct from the mobility exponent $\alpha=4$ in the constitutive model. The quadratic and linear factors are approached as $\alpha_{\mathrm w}\to0$ and $1$, respectively; any nonzero coefficient gives a linear leading-order approach to the actual wall.

The factors in Eqs.~(\ref{eq:steady_separate_trials}) and~(\ref{eq:wall_mixture}) impose no slip and the prescribed zero wall concentration exactly, yielding zero actual-wall transverse flux for the adopted closure with finite lift regularization. They do not prescribe the concentration slope or the thickness of a depleted region. For finite network outputs, interior concentration lies strictly between zero and $\phi_m$, so a finite depleted interval is approximated rather than represented identically. The signed-coordinate trial is smooth and likewise approximates any reflected centre cusp in the reference. Velocity and concentration symmetry, momentum, zero interior transverse flux, and total discharge remain enforced through losses.

The networks must learn the interior velocity and concentration profiles, including central enrichment and the position and sharpness of the near-wall transition. All four configurations use the same wall-factor family, with its mixture coefficient learned rather than selected from the reference profile; this coefficient is not interpreted as a physical layer property. No layer-thickness observations are supplied in either steady study.

The losses retain momentum, transverse migration flux, observed fields, discharge, and field symmetry, with the common training protocol in Sec.~\ref{sec:training}. Flux is normalized by $U_{\mathrm{ref}}C_j$, where $C_j=2(2a/H)^2/9$, momentum by the prescribed pressure gradient, and concentration residuals by discharge hematocrit. All four cases use the sampling summarized in Table~\ref{tab:model-classifications}.

The steady training discharge fraction uses the original equal-weight interior rule,
\begin{equation}
\phi_{D,100}=\frac{\sum_{k=1}^{100}[\phi_\theta u_\theta+j_{x,\theta}](y_k)}{\sum_{k=1}^{100}u_\theta(y_k)},\qquad y_k=Hk/101.
\label{eq:discharge_training_rule}
\end{equation}
Independent dense and refined Gauss--Legendre integration check discharge beyond the training rule. 

Central enrichment and near-wall depletion are recovered at both channel heights and discharge hematocrits (Fig.~\ref{fig:inv_cfl_s}). These structures emerge from the coupling of observed velocity to particle transport, with prescribed forcing and discharge supplying the global physical constraints. For the steady reference solution, zero transverse flux requires $\partial_y\Pi_p=\phi L_y$ wherever mobility is nonzero. This reference balance supplies the interior migration constraint used in training. The reconstructed concentration profile extends beyond the endpoint depletion imposed by the trial map, and its departure from local balance is assessed independently.

Independent relative $L_2$ errors for cases 1--4 are $0.093\%$, $0.995\%$, $0.052\%$, and $0.984\%$ for velocity and $0.741\%$, $5.275\%$, $0.302\%$, and $3.662\%$ for concentration. The lower-loading cases recover concentration to below $1\%$ at both channel heights. Higher loading increases concentration error despite comparably close velocity fits, revealing the sensitivity of cellular reconstruction to errors that are less apparent in the observed flow. In these four tests, the larger channel has a smaller concentration error at each loading, while higher loading increases the error at each height.

The independently integrated particle-discharge fractions are $0.149716$, $0.289331$, $0.149916$, and $0.297449$, against the prescribed values $0.15$, $0.30$, $0.15$, and $0.30$. Case 2 combines the largest discharge deficit with the largest concentration error. This association does not isolate the cause of the reconstruction error. 

\subsubsection{Inverse estimation of the lift exponent from velocity and concentration observations}
\label{sec:beta_design}
Joint velocity and hematocrit observations connect the rheological signature of the suspension to the wall-distance dependence of migration. Concentration specifies the distribution entering particle stress and lift, while velocity constrains its rheological consequences. We estimate the lift exponent in the same four channel configurations, preserving the confinement and loading conditions of the hidden-field reconstruction.

The four configurations and field representations remain unchanged, with concentration added at the same 62 velocity-observation locations. The lift exponent is optimized from $\beta=1.0$ alongside both networks and the wall-mixture coefficient; the generating value $1.20$ is withheld from the loss. Concentration observations use the normalization in Sec.~\ref{sec:loss_handling}, and training follows the common protocol. The fitted exponent is unconstrained and receives the same $0.01$ weight decay as the network parameters; the numerical wall-mixture logit has zero weight decay.

The fitted lift exponents approach the generating value $\beta_{\rm ref}=1.20$ across all four configurations, with final estimates between $1.19371$ and $1.20061$ (Fig.~\ref{fig:inv_beta_s} and Table~\ref{tab:beta-recovery}). Relative exponent errors range from $0.027\%$ to $0.524\%$, while velocity and concentration errors remain below $0.26\%$ and $0.85\%$, respectively. The joint observations recover the lift exponent with sub-percent error at both confinements and loadings.

Concentration observations penalize compensating changes in the particle distribution, allowing the joint loss to estimate the lift exponent through stress--migration balance. Within the adopted closure, the fitted concentration and velocity determine mixture shear stress and particle normal stress, and the inferred exponent controls the wall-distance dependence of the lift contribution to migration. Parameter recovery thus uses the joint spatial signatures of particle stress, migration, and rheology. The complementary roles of the observations are explicit: velocity alone supports the prescribed-parameter concentration reconstruction, while the added concentration data constrain calibration of the migration law. Case 2 retains the largest exponent and concentration errors, consistent with its greater reconstruction difficulty in the prescribed-parameter study. 

\begin{table}[htbp]
\centering
\small
\caption{Lift-exponent estimation with both velocity and concentration observed after exactly 10,000 epochs from fresh initialization. All generating exponents are $1.20$, initial exponent estimates are $1.0$, and initial mixture coefficients are $0.5$. Relative $L_2$ field errors (\%) use 16,002 uniformly spaced full-channel evaluation points, predominantly distinct from the 62 observation positions; both sets derive from the same noiseless ground-truth solution.}
\label{tab:beta-recovery}
\begin{tabular}{@{}crrrrr@{}}
\toprule
Case & $\alpha_{\mathrm w}$ & Inferred $\beta$ & $\beta$ error (\%) & $u$ error (\%) & $\phi$ error (\%)\\
\midrule
1 & 0.2143 & 1.20041 & 0.034 & 0.024 & 0.089\\
2 & 0.6396 & 1.19371 & 0.524 & 0.178 & 0.848\\
3 & 0.2392 & 1.19967 & 0.027 & 0.023 & 0.139\\
4 & 0.6228 & 1.20061 & 0.051 & 0.253 & 0.386\\
\bottomrule
\end{tabular}
\end{table}

\subsubsection{Sensitivity of lift-exponent inference to measurement noise}
\label{sec:noise_robustness}
Measurement noise perturbs the two observed fields through which the lift law is inferred. Repeated Gaussian perturbations quantify the resulting variation in the recovered exponent and reconstructed profiles, with initialization and training policy held fixed.

Both observed fields are perturbed in the four steady parameter-estimation cases. For $q\in\{u,\phi\}$, each interior observation is replaced by $q_i^{\mathrm{obs}}=q_i^{\mathrm{clean}}+\eta\sigma_q\xi_i$, where $\xi_i\sim\mathcal N(0,1)$ are independent draws and $\sigma_q$ is the population standard deviation of the 60 clean interior observations of that field. We use $\eta=0.01$, $0.05$, and $0.10$, with five independent noise realizations per case and level. The same underlying draws are scaled across levels to permit paired comparisons, with independent draws for velocity and concentration. The two prescribed wall values remain exact; noisy interior measurements are not clipped. All physical inputs, observation locations, network initialization, trial maps, optimizer settings, and update budgets match the clean study. The coefficient-recalibration policy is unchanged, although the coefficients respond to the noisy-data gradients. Errors are evaluated against the clean numerical reference on the independent dense grid, rather than against the perturbed observations.

\begin{figure}[p]
\centering
\captionsetup{font=small,skip=5pt}
\sbox{\fullpagecaptionbox}{%
\begin{minipage}{\textwidth}
\caption{Lift-exponent estimation and observation-noise sensitivity. The first four rows (a--p) retain clean cases 1--4, showing velocity, concentration, raw normalized losses, and $\beta$ recovery. Blue curves are PINN predictions and open circles ground truth; both fields are observed at 62 locations. The exponent starts at $1.0$, with generating $\beta=1.20$ shown dashed. Faint losses are individual updates, solid curves 250-update averages, and dotted lines coefficient recalibrations. The added row (q--s) shows relative errors in $\beta$, velocity, and concentration against clean ground truth. Noise is $1\%$, $5\%$, or $10\%$ of each field's clean interior signal standard deviation. Curves distinguish cases; symbols are five-realization means and bars their minimum--maximum ranges. Zero-noise points are the original clean results. The noise protocol is specified in Sec.~\ref{sec:noise_robustness}. }
\label{fig:inv_beta_s}
\end{minipage}}
\includegraphics[width=\textwidth,height=\dimexpr\textheight-\ht\fullpagecaptionbox-\dp\fullpagecaptionbox-12pt\relax,keepaspectratio]{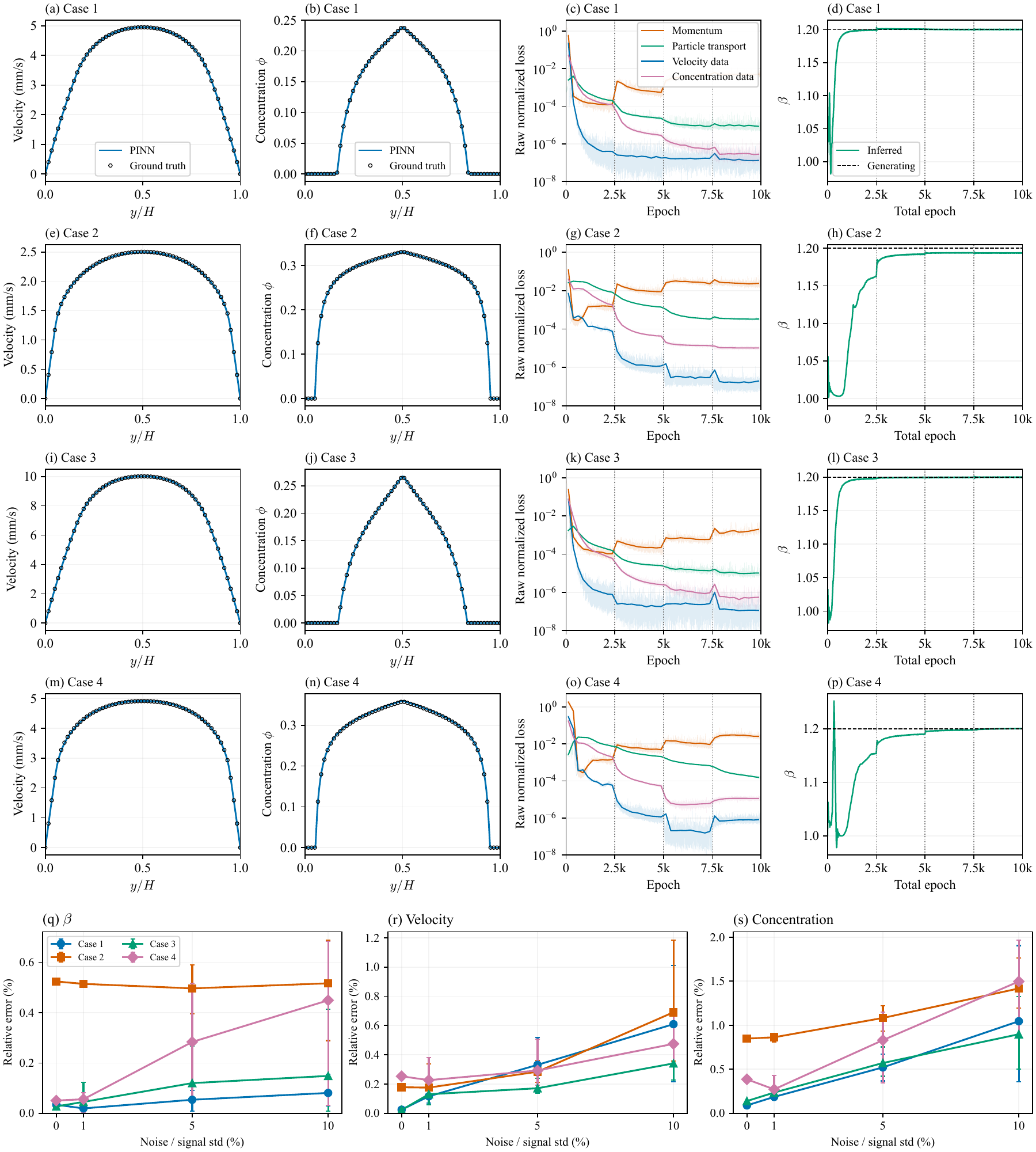}
\par\nointerlineskip
\usebox{\fullpagecaptionbox}
\end{figure}

Figure~\ref{fig:inv_beta_s}(q--s) reports the relative errors in $\beta$, velocity, and concentration. Symbols show means over five realizations, with bars spanning their minimum and maximum; the zero-noise points retain the original clean runs. At $1\%$ noise, case-mean errors range from 0.019\%--0.514\% for $\beta$, 0.116\%--0.227\% for velocity, and 0.186\%--0.863\% for concentration; at $5\%$ they span 0.054\%--0.496\%, 0.171\%--0.331\%, and 0.521\%--1.083\%, respectively. At $10\%$ noise, the corresponding ranges are 0.081\%--0.517\%, 0.341\%--0.691\%, and 0.898\%--1.497\%. The realization ranges measure sensitivity to the observation perturbations under fixed network initialization; they are not confidence intervals. Across all 60 runs, the largest individual relative errors are 0.687\% for the exponent, 1.183\% for velocity, and 1.968\% for concentration. Joint velocity and concentration observations retain sub-percent exponent recovery across all noise realizations, with field errors below $2\%$.

\subsection{Transient reconstruction during pressure-driven flow initiation}
\label{sec:transient_results}
\label{sec:startup_design}
Flow initiation couples the onset of hydrodynamic loading to the development of cellular segregation. Starting from uniform hematocrit removes a pre-existing depletion layer: central enrichment and wall depletion develop through migration as pressure rises. Reconstructing this evolution from velocity observations connects the changing rheological response to the formation of an unobserved concentration field.

\begin{figure}[p]
\centering
\captionsetup{font=small,skip=5pt}
\sbox{\fullpagecaptionbox}{%
\begin{minipage}{\textwidth}
\caption{Pressure-ramp reconstruction from rest at uniform concentration. Rows (a--c), (d--f), (g--i), and (j--l) are velocity, concentration, mixture shear stress, and particle normal stress. Columns are ground truth, the PINN, and ground truth minus the PINN. Paired fields share colour limits. Time axes are symmetric logarithmic and linear below $10^{-3}\,\mathrm s$. Panels (m,n) are offset profiles: blue curves are the PINN and open symbols are the ground truth. Panel (o) shows the raw normalized losses; dotted lines mark coefficient recalibrations. Positive-time concentration and both stresses are withheld from training. Shear stress is the signed tangential mixture stress; negative particle normal stress denotes transverse particle-phase compression. The setup is given in Sec.~\ref{sec:transient_results}. }
\label{fig:transient}
\end{minipage}}
\includegraphics[width=\textwidth,height=\dimexpr\textheight-\ht\fullpagecaptionbox-\dp\fullpagecaptionbox-12pt\relax,keepaspectratio]{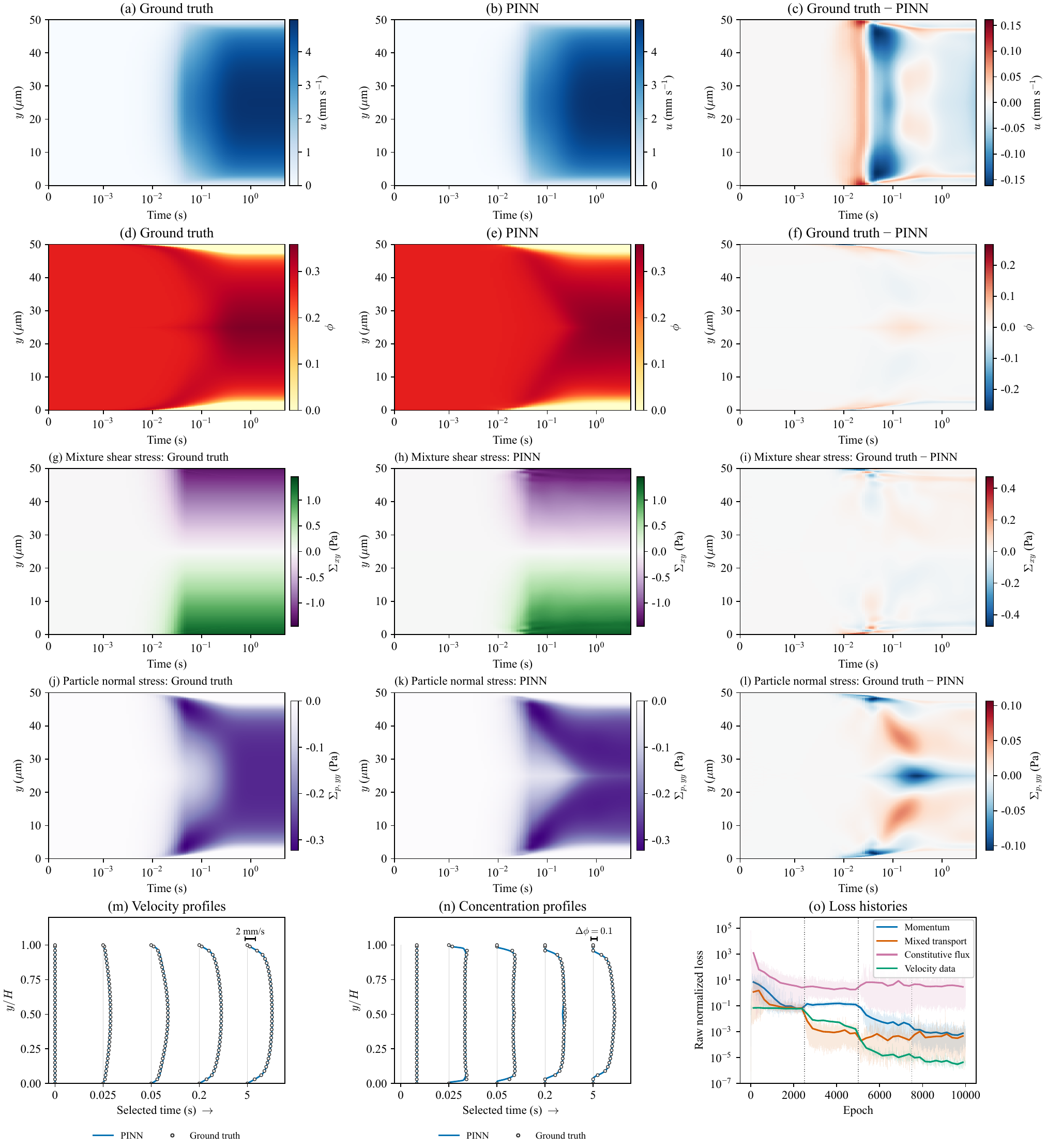}
\par\nointerlineskip
\usebox{\fullpagecaptionbox}
\end{figure}

For Fig.~\ref{fig:transient}, the full channel height is $H=50\,\mu\mathrm m$, the initial concentration is $\phi_0=0.26553083$, and $u(y,0)=0$. Constitutive parameters, including $h_0=10^{-12}\,\mathrm m$ and $\beta=1.2$, match steady case 4 (Sec.~\ref{sec:steady_design}). The lift-amplitude and reference-length convention remains Eq.~(\ref{eq:channel_lift_convention}). Pressure driving and the nonlocal shear correction increase together from zero:
\begin{equation}
G(t)\equiv-\partial_xp=G_0S(t),\qquad
\dot\gamma_{\mathrm{nl}}(t)=\frac{aU_{\mathrm{ref}}}{L^2}S(t)=56.4S(t)\,\mathrm{s^{-1}},
\label{eq:startup_driving}
\end{equation}
where $G_0=52{,}000\,\mathrm{Pa\,m^{-1}}$, $U_{\mathrm{ref}}=0.0125\,\mathrm{m\,s^{-1}}$, $L=H/2$, and
$S(t)=3\xi^2-2\xi^3$ for $0\leq t\leq T_r$, where $\xi=t/T_r$ and $T_r=0.05\,\mathrm s$; thereafter $S(t)=1$.
The mean flow responds to pressure and concentration and is not prescribed. Instantaneous Stokes momentum is retained: this is a quasi-steady pressure-ramp problem, not a simulation of inertial acceleration. The solvent momentum-diffusion time $L^2\rho/\mu_f=4.81\times10^{-4}\,\mathrm s$ is approximately $0.0096T_r$. We ramp the nonlocal correction with the pressure so that particle stress and migration vanish at rest. This startup-specific prescription extends the published steady closure to the initially quiescent suspension.

No slip and zero transverse particle flux apply at both walls. Section-average hematocrit remains $\phi_0$, while wall concentration evolves from the idealized uniform initial state. The reference uses conservative finite-volume transport with instantaneous Stokes momentum; its last mesh doubling changes concentration by at most $0.344\%$. The paired pressure and nonlocal-shear ramps define the migration clock $\vartheta(t)=\int_0^tS(s)\,ds$ used below. 

The reconstruction uses 2,501 velocity observations at 61 times and 41 cross-channel positions, including $t=0$; 22 observation times lie within the ramp. Initial concentration is supplied, while all positive-time concentration and particle-flux values are withheld.

Following the mixed-variable principle~\cite{rao2020mixed}, we represent migration flux as an auxiliary particle-network output and enforce its constitutive consistency with velocity and concentration. This reduces the derivative order in the conservation loss.

The startup particle network has two outputs, $\mathcal N_\phi$ and $\mathcal N_q$, for concentration logit and flux amplitude, sharing its hidden layers (Table~\ref{tab:model-classifications}). On $z=|2y/H-1|$, write $v=u/U_{\mathrm{ref}}$, $C_j=2(a/L)^2/9$, $g_0=G_0L^2/(\mu_fU_{\mathrm{ref}})=2$, and $q=j_y/(U_{\mathrm{ref}}C_j)$, positive from centre toward the right wall. With $r(t)=2\log(1+t/\tau)/\log(1+T/\tau)-1$, $\tau=0.01\,\mathrm s$, $T=5\,\mathrm s$, and $\chi(t)=\vartheta(t)/[\vartheta(t)+\tau]$, the startup instance of the shared trial framework is
\begin{align}
v_\theta(z,t)&=S(t)(1-z^2)\left[\frac{g_0}{2}(1-\phi_0/\phi_m)^2+\chi(t)\mathcal N_u(z^2,r(t))\right],\\
\phi_\theta(z,t)&=\phi_m\operatorname{sigmoid}\!\left[\operatorname{logit}(\phi_0/\phi_m)+\chi(t)\mathcal N_\phi(z,r(t))\right],\\
\widehat q_\theta(z,t)&=g_0\phi_0S(t)z(1-z)\mathcal N_q(z,r(t)).
\label{eq:transient_trials}
\end{align}
Here $\mathcal N_u$ is the independent flow-network output. The maps impose no slip, the initial fields, and zero auxiliary flux at centre and wall, with concentration bounds and exact velocity symmetry. Wall depletion is not prescribed. The networks learn the evolving interior fields and flux; constitutive consistency remains a loss constraint, so exact auxiliary endpoint values do not guarantee zero constitutive flux. The parameter $\tau$ sets the numerical initial-state blend, not a physical relaxation time.

Integrating momentum from the centre gives $\partial_zv/(1-\phi/\phi_m)^2+g_0S(t)z=0$. Particle conservation gives
\begin{equation}
q(z,t)+\frac{L}{U_{\mathrm{ref}}C_j}\int_0^z\partial_t\phi(\zeta,t)\,d\zeta=0.
\label{eq:transient_transport_integral}
\end{equation}
Equation~(\ref{eq:transient_transport_integral}) retains accumulation and follows from conservation and zero centre flux. For the mixed startup calculation it is evaluated with $q=\widehat q_\theta$; an additional constitutive residual ties this output to the stress--lift flux $q_{\mathrm{cl}}(u_\theta,\phi_\theta)$ obtained from Eq.~(\ref{eq:j2}). Momentum uses the fixed terminal-forcing scale $g_0$, which remains finite at zero pressure; transport and constitutive consistency use $g_0\phi_0$. The five loss components are momentum, mixed transport, constitutive flux, inventory, and velocity data. Constitutive consistency uses the interior Gauss--Legendre average in Eq.~(\ref{eq:spatial_mean}); momentum and mixed transport use equal-point averages, and inventory uses Gauss quadrature. Exact auxiliary endpoint fluxes require no separate flux penalty. 

As pressure and the prescribed nonlocal shear rise from zero, the initially uniform suspension develops a cell-rich interior bounded by depleted wall regions (Fig.~\ref{fig:transient}). The reconstructed concentration follows this redistribution from the known initial state using only velocity observations at positive times. The evolving velocity profile therefore carries information about the emergence of cellular segregation, beyond the imposed increase in pressure.

The sampled space--time relative $L_2$ errors are $0.71\%$ for velocity and $2.34\%$ for concentration; the corresponding physical-time-integrated values are $0.68\%$ and $2.17\%$. The maximum relative section-inventory error is $0.786\%$. The time-selected profiles resolve the departure from the initially flat concentration and its progression toward the depleted-wall state. Errors are largest during early startup, with worst sampled-time relative errors of $10.98\%$ for velocity and $9.33\%$ for concentration. 

The stress maps in Fig.~\ref{fig:transient}(g--l) show how flow generates particle-phase compression as the initially uniform suspension reorganizes. In the MSBM, the negative transverse normal stress represents the compressive contribution of cell-scale hydrodynamic interactions through a concentration-dependent normal viscosity. It is a flow-induced suspension stress, rather than stored elastic compression: Eq.~(\ref{eq:displayed_stresses}) evaluates it from the current concentration and effective shear rate. At the initial quiescent state, both local shear and the ramped nonlocal correction are zero, so particle normal stress vanishes despite finite hematocrit. As the pressure ramp activates both contributions, compression develops within the cell-containing region, and its transverse gradient contributes to migration together with wall lift. The developing concentration field then changes the normal viscosity, coupling the evolving stress distribution back to cellular redistribution.

Mixture shear and particle normal stress resolve different aspects of this process. Mixture shear stress grows from zero during the pressure ramp, is zero at the centre, and has opposite signs in the two channel halves because the velocity gradient reverses there. These signs denote opposite shear directions, not opposite flow directions. After the ramp, the exact shear-stress profile remains fixed by $G_0$, even while concentration continues to redistribute: at a given stress, cell enrichment increases viscosity and reduces the required local shear rate. The wall magnitude approaches $1.30\,\mathrm{Pa}$, whereas the transverse particle normal stress develops compressive bands inside the cell-containing region. The compressive bands lie where appreciable cell content overlaps appreciable shear; their largest magnitude therefore need not coincide with the concentration maximum. Depletion reduces the particle contribution near the wall despite the large local shear; the nonlocal term permits finite particle compression at the centre even when the local shear is zero. The PINN reproduces the emergence of these interior bands, while the difference maps show errors at the depletion transitions and in the interior during early redistribution.

\subsection{Transient reconstruction under pulsatile pressure driving}
\label{sec:pulsatile_results}
\label{sec:pulsatile_design}
Pulsatile driving couples repeated changes in shear loading to finite-rate particle migration. At fixed section inventory, local hematocrit varies as cells redistribute across the channel, making the amplitude and timing of the response essential to its reconstruction. The accompanying particle-stress field resolves how this cyclic organization changes the mechanical contribution of the cell phase.

\begin{figure}[p]
\centering
\captionsetup{font=small,skip=5pt}
\sbox{\fullpagecaptionbox}{%
\begin{minipage}{\textwidth}
\caption{Pulsatile reconstruction at $75\%$ pressure modulation. Rows (a--c), (d--f), (g--i), and (j--l) are velocity, concentration, mixture shear stress, and particle normal stress. Columns are ground truth, the PINN, and ground truth minus the PINN. Particle-normal-stress colours use $[-0.5,0]\,\mathrm{Pa}$ and the difference colours use $\pm0.04\,\mathrm{Pa}$; colour-bar extensions mark saturated values. Panels (m--o) are offset profiles: black curves are the PINN and open symbols are the ground truth, coloured by the times in (p). Panels (p--r) are pressure, concentration at $y=3\,\mu\mathrm m$, and the raw normalized losses. Positive-time concentration and both stresses are withheld from training. Shear stress tracks applied loading; negative particle normal stress identifies compression in the cell-containing region. The setup is given in Sec.~\ref{sec:pulsatile_results}. }
\label{fig:pulsatile}
\end{minipage}}
\includegraphics[width=\textwidth,height=\dimexpr\textheight-\ht\fullpagecaptionbox-\dp\fullpagecaptionbox-12pt\relax,keepaspectratio]{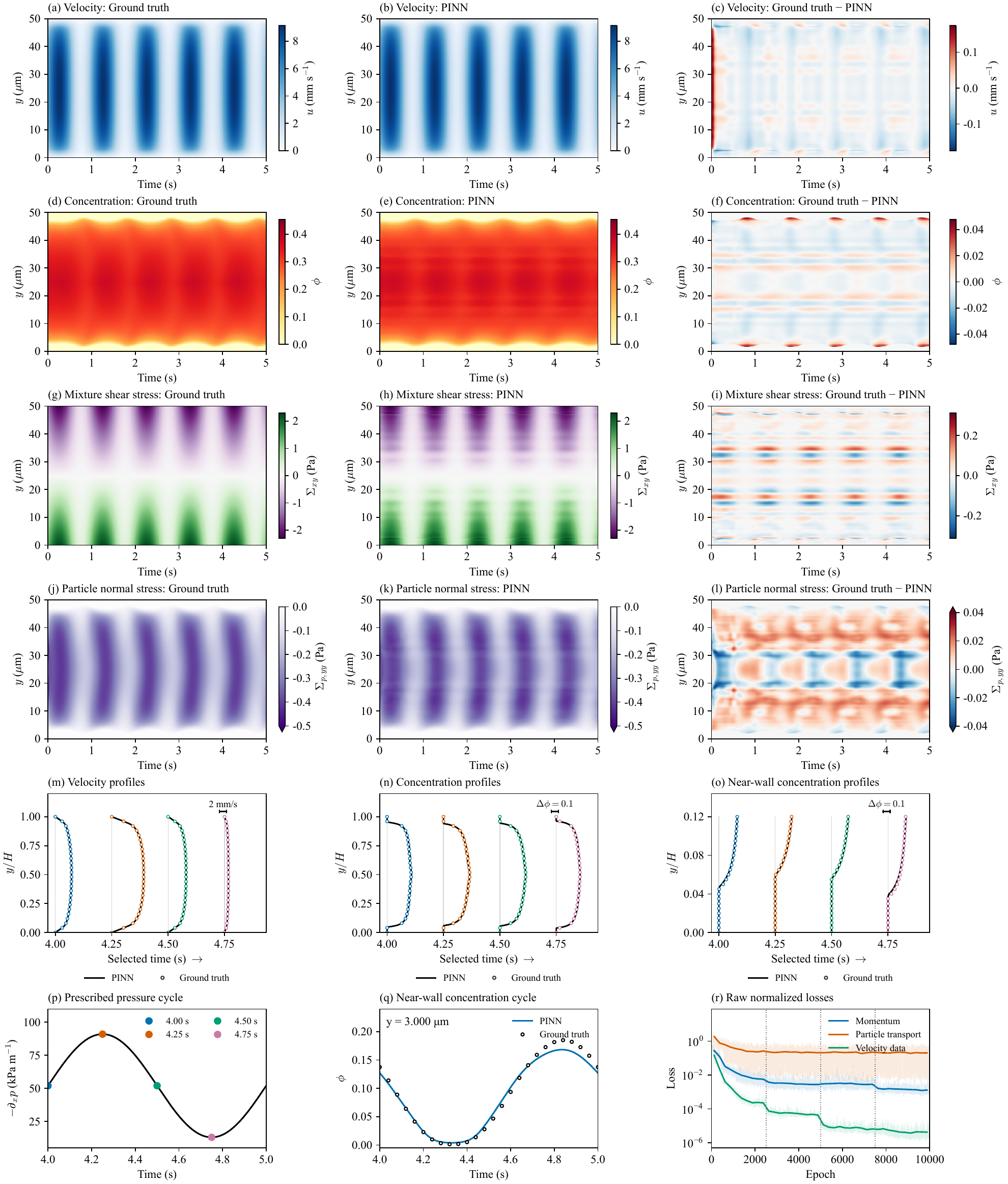}
\par\nointerlineskip
\usebox{\fullpagecaptionbox}
\end{figure}

For Fig.~\ref{fig:pulsatile}, a planar channel of full height $H=50\,\mu\mathrm m$ is driven for five cycles by
\begin{equation}
G(t)\equiv-\partial_xp=G_0[1+\epsilon\sin(2\pi ft)],\qquad
G_0=5.2\times10^4\,\mathrm{Pa\,m^{-1}},\quad\epsilon=0.75,\quad f=1\,\mathrm{Hz}.
\label{eq:pulsatile_driving}
\end{equation}
The mean velocity responds to the prescribed pressure gradient and is not constrained. Constitutive parameters and the lift convention match steady case 4 (Sec.~\ref{sec:steady_design}), including $h_0=10^{-12}\,\mathrm m$. The nonlocal shear correction is held at $aU_{\mathrm{ref}}/L^2=56.4\,\mathrm{s^{-1}}$, where $L=H/2$ and $U_{\mathrm{ref}}=0.0125\,\mathrm{m\,s^{-1}}$ is a normalization, not an imposed mean velocity. Momentum is treated as instantaneous Stokes equilibrium. The Womersley number $L\sqrt{2\pi f\rho/\mu_f}=0.055$ supports this approximation; the calculation does not include fluid inertial phase lag.

We choose $75\%$ modulation to resolve a pronounced temporal response; its shear-stress magnitude and physiological context are discussed in Sec.~\ref{sec:limitations}.

A nonuniform initial concentration produces an initial redistribution before the recurring response. With $z=|2y/H-1|$, define
\begin{align}
\phi_{\mathrm{init}}(z)&=\phi_{\mathrm{eq}}(z)+0.12\,[b(z;0.30)-b(z;0.65)],\\
b(z;c)&=\left[\max\left\{1-\left(\frac{z-c}{0.10}\right)^2,0\right\}\right]^3,
\end{align}
where $\phi_{\mathrm{eq}}$ is the steady case-4 profile. The two compact perturbations have equal integrals and lie away from the centre and depleted wall region. They preserve the section-average concentration $\overline\phi=0.26553083$ and the initial boundary compatibility. The initial velocity is the Stokes solution for this concentration and $G(0)$. No slip and zero transverse particle flux apply at the walls, with zero centre flux on the reflected half-channel. Section inventory, rather than discharge hematocrit, is conserved during the transient evolution.

The conservative finite-volume reference changes by at most $0.187\%$ in concentration under the last mesh doubling and preserves section inventory to numerical precision. Its mean velocity ranges from $0.90$ to $7.62\,\mathrm{mm\,s^{-1}}$. The reconstruction receives 2,501 velocity observations at 61 uniformly spaced times and 41 cross-channel positions, including the initial velocity. Initial concentration is supplied; its subsequent evolution is withheld. 

The shared architecture in Sec.~\ref{sec:pinnarch} receives known forcing-phase features to represent the recurring response. Their inputs are $(z^2,r,\sin(2\pi ft),\cos(2\pi ft))$ for flow and $(z,r,\sin(2\pi ft),\cos(2\pi ft))$ for concentration, where $r(t)=2\log(1+t/\tau)/\log(1+T/\tau)-1$, $\tau=0.01\,\mathrm s$, and $T=5\,\mathrm s$. Let $\chi(t)=t/(t+\tau)$, $s(z)=1-z^2$, and $P(t)=G(t)/G_0$. The pulsatile instance of Eq.~(\ref{eq:shared_trial_framework}) is
\begin{align}
\frac{u_\theta}{U_{\mathrm{ref}}}&=P(t)s(z)\left[V_{\mathrm{init}}(z)+\chi(t)\mathcal N_{\theta_u}\right],\\
\phi_\theta&=[1-\chi(t)]\phi_{\mathrm{init}}(z)
+\chi(t)\phi_m\left[1-\exp\{-s(z)\operatorname{softplus}(\mathcal N_{\theta_\phi})\}\right],
\label{eq:pulsatile_trials}
\end{align}
where $V_{\mathrm{init}}=u(y,0)/[U_{\mathrm{ref}}s(z)]$ uses its finite wall limit. The map incorporates the supplied initial velocity and concentration, no slip, wall depletion, and centre velocity symmetry exactly, while preserving concentration bounds and allowing a reflected concentration cusp. The reference steady profile and prescribed perturbations define the known initial concentration. The networks learn its subsequent redistribution, cycle-dependent concentration response, and the accompanying velocity adjustment; $P(t)$ and the phase features encode the driving. Momentum, constitutive transport, centre/wall flux, inventory, and observed velocity remain enforced through losses. Unlike startup, flux is evaluated directly from the learned fields rather than represented by an auxiliary output. The absolute-shear derivative at the centre uses its one-sided half-channel limit.

The loss combines centre-integrated momentum and particle conservation [Eq.~(\ref{eq:transient_transport_integral})], centre/wall flux, inventory, and velocity observations. Momentum is normalized by $g_p(t)=G(t)L^2/(\mu_fU_{\mathrm{ref}})$; transport and boundary flux use $g_p(0)\overline\phi$. Only the transport residual uses the Gauss--Legendre-weighted mean in Eq.~(\ref{eq:spatial_mean}); momentum uses equal-point averaging and inventory uses Gauss quadrature. Flux is evaluated constitutively from velocity and concentration, so no auxiliary-flux consistency loss is needed. Sampling and optimization follow Sec.~\ref{sec:training}. 

Under periodic pressure driving, instantaneous Stokes flow responds to both the forcing and the evolving concentration-dependent viscosity, while particle migration retains a finite redistribution time (Fig.~\ref{fig:pulsatile}). The concentration response is spatially heterogeneous: the strongest recurring variations occur near the depletion interfaces. The phase-selected profiles at $4.00$, $4.25$, $4.50$, and $4.75\,\mathrm s$ distinguish rising mean pressure gradient, its maximum, falling mean pressure gradient, and its minimum. Their differences show how the same channel supports changing local cell distributions over a cycle, even though its total cellular inventory is fixed.

Velocity and concentration sampled relative $L_2$ errors are $0.51\%$ and $1.89\%$, with physical-time-integrated values of $0.42\%$ and $1.94\%$. Maximum relative section-inventory and mean-flow errors are $0.80\%$ and $2.86\%$, respectively. At $y=3.000\,\mu\mathrm m$, the location of the largest reference oscillation, the reconstructed peak-to-peak concentration change is $0.1644$, compared with $0.1837$ in the reference, an amplitude underestimate of approximately $10.5\%$. Reference and reconstructed peaks occur at $4.840$ and $4.835\,\mathrm s$, and both troughs occur at $4.330\,\mathrm s$ on the exported grid. The reconstructed peak timing agrees with the reference to within one exported time interval.

The near-wall cellular response strengthens with pressure modulation. Increasing pressure modulation from $50\%$ to $75\%$ increases the last-cycle concentration amplitude at the common location $y=2.875\,\mu\mathrm m$ from $0.1326$ to $0.1772$ and the space--time RMS fluctuation from $0.0114$ to $0.0179$. This response is concentrated near the depleted-layer transition. Pressure modulation thus changes local cellular organization as well as bulk flow.

The stress contours in Fig.~\ref{fig:pulsatile}(g--l) distinguish cyclic applied loading from the particle contribution that depends on cellular redistribution. Because $G(t)>0$ throughout the cycle, the shear direction in each channel half is maintained while its magnitude oscillates; the wall-stress magnitude spans $0.325$--$2.275\,\mathrm{Pa}$. Particle compression is concentrated in two interior bands rather than at the walls or at the concentration maximum. This pattern follows from the competition between rising shear away from the centre and declining cell content toward the depleted walls. The wavy edges of the compressive bands express the combined modulation of shear and the redistribution of cells near the depletion interfaces. Increasing or decreasing forcing changes the local-shear contribution to normal stress immediately for a given concentration, while particle conservation gives concentration its own redistribution time. A contour of fixed normal stress therefore moves as both factors evolve; it need not track a material boundary of the cell-rich region. The paired concentration and stress contours distinguish this change in mechanical loading from the accompanying change in cellular organization.

The pressure minimum is $0.25G_0$, so Fig.~\ref{fig:pulsatile} depicts alternating stronger and weaker forward flow, with no cessation or reversal. Particle compression weakens during the low-flow portion of the cycle but persists, including a contribution from the constant nonlocal shear correction. At the centre, that correction sustains normal stress even though the local shear rate is zero. Where particles remain, the adopted closure gives zero normal stress when both shear contributions vanish, as they do at the initial state of Fig.~\ref{fig:transient}. The stress bands describe a continuum mechanical field, not cell filaments or aggregates. Their narrowing or weakening thus indicates a change in the stress distribution; the concentration contours separately report cellular redistribution. The PINN recovers the paired compressive bands and their cyclic variation. The difference maps locate shear errors within the channel interior and normal-stress errors within the cell-rich region and near its edges. These differences test velocity derivatives and nonlinear constitutive evaluation more stringently than profile agreement alone. The restricted normal-stress colour scale resolves the bulk variation, with extensions marking saturated extrema.

\section{Discussion}
\label{sec:limitations}
The reciprocal coupling between particle organization and flow provides a route from observed mixture motion to hidden concentration. Concentration-dependent shear viscosity links particle distribution to velocity gradients, while particle normal-stress gradients and wall lift govern relative migration. The blood-flow examples demonstrate this mechanism through hematocrit reconstruction. The steady reconstructions recover central enrichment and near-wall depletion across both channel heights and discharge hematocrits, and the transient reconstructions recover their evolution from velocity observations and known initial concentration, with concentration errors of $2.34\%$ during startup and $1.89\%$ under pulsatile forcing. The reconstructions connect observed flow to suspended-phase organization through both its rheological signature and its migration balance.

Cell loading affects hematocrit reconstruction more strongly than velocity fitting in the four steady configurations. Concentration errors remain below $1\%$ in the two lower-loading cases and reach several percent at higher loading, while velocity errors remain below $1\%$ throughout. The same reconstruction procedure resolves central enrichment and near-wall depletion at both channel heights, with larger concentration errors at higher loading. Concentration enters the constitutive stresses nonlinearly, making its reconstruction a stricter test than velocity fitting. The independently evaluated concentration errors quantify the cellular information recovered beyond the velocity fit. The wall-factor mixture accommodates both channel heights and loadings within one trial family; its learned coefficient serves the numerical representation rather than defining a physical cell-free-layer thickness.

The lift-exponent study addresses a complementary use of the framework: estimating a migration parameter when both flow and concentration are available. Joint velocity and concentration observations calibrate the wall-distance exponent with sub-percent error across all four cases. Concentration observations constrain the particle distribution, while the velocity and momentum balance constrain its rheological consequences. Here the joint observations recover the specified wall-distance exponent to within $0.524\%$ in the clean tests; the lift amplitude and other constitutive inputs remain fixed. Parameter calibration and hidden-field reconstruction therefore address distinct tasks: the former estimates migration physics from two observed fields, while the latter reconstructs unobserved concentration using prescribed constitutive parameters.

The transient cases extend the reconstruction from spatial organization to redistribution over time. During pressure-ramp startup, the initially uniform suspension develops central enrichment and wall depletion as flow and migration become active. Velocity observations, particle conservation, and the known initial state recover this evolving cellular field without positive-time concentration data. The pulsatile case probes a different response: repeated changes in forcing modulate the concentration most strongly near the depletion interfaces. The reconstructed local cycle resolves the timing of the reference oscillation and underestimates its amplitude by approximately $10.5\%$ at the location of largest variation. These results connect changes in measured flow to both the establishment of a depleted layer and its modulation under time-dependent driving.

The modulation amplitude is selected to expose a pronounced temporal reconstruction problem within physiologically plausible shear-stress magnitudes. For the planar, symmetric Stokes solution, $|\tau_w(t)|=G(t)H/2$, giving $1.30\,\mathrm{Pa}$ in all four steady cases, $0$--$1.30\,\mathrm{Pa}$ during startup, and $0.325$--$2.275\,\mathrm{Pa}$ in the pulsatile case. For context, wall stresses estimated in human conjunctival microvessels ranged from $0.28$ to $9.55\,\mathrm{Pa}$, with mean $1.54\,\mathrm{Pa}$~\cite{koutsiaris2007shear}; this comparison supports the stress magnitude rather than a matched vessel-specific waveform. We use $75\%$ pressure-gradient modulation as an idealized strong-forcing benchmark. More moderate modulation is motivated by cardiac microvascular measurements: Santisakultarm \textit{et al.}~\cite{santisakultarm2012pulsatile} reported mean peak-to-peak RBC-speed modulations of $43\%$, $28\%$, and $10\%$ in mouse cortical arterioles, capillaries, and venules, respectively. At approximately constant hydraulic resistance, a sinusoidal forcing amplitude $\epsilon$ gives peak-to-peak velocity modulation of approximately $2\epsilon$, making $\epsilon\approx0.20$ a useful arteriolar-scale comparator. This estimate relates RBC-speed modulation to pressure-gradient amplitude under approximately constant hydraulic resistance; the coupled calculation also accounts for concentration-dependent changes in resistance.

The larger concentration excursion at $75\%$ modulation strengthens the temporal signature of redistribution relative to the $50\%$ reference case. Smaller cellular excursions and weaker concentration-dependent velocity signatures are expected at moderate modulation, such as the approximately $20\%$ comparator above. That regime is not evaluated in the present reconstructions.

The stress results distinguish imposed shear loading from concentration-dependent particle compression. At fixed pressure gradient, redistribution changes the velocity gradient and hydraulic resistance while the exact mixture shear-stress profile remains $G(t)(H/2-y)$. A depleted near-wall region therefore carries mixture shear even though its particle normal stress is small. Conversely, nonzero particle normal stress at the centre is allowed by the nonlocal correction despite zero local shear. Combining the two closures in Eq.~(\ref{eq:displayed_stresses}) gives $\Pi_p=\lambda_2K_n(\phi/\phi_m)^2|\Sigma_{xy}|+\mu_f\lambda_2\mu_n(\phi)\dot\gamma_{\mathrm{nl}}$ for the constitutive fields. This identity explains why cell loading and shear jointly set the compressive bands and why neither velocity amplitude nor hematocrit alone locates the largest particle compression. In the migration law, $-\partial_y\Pi_p$ competes with $\phi L_y$; their cancellation gives zero steady transverse flux, while their imbalance drives redistribution. The transient maps reconstruct the continuum particle stress underlying this balance, while independent flux diagnostics identify local stress-gradient errors. For the adopted suspension closure, the normal stress represents hydrodynamically generated compression within the particle phase; in the blood-flow examples, this is the continuum cell phase. Its cyclic variation reflects mechanical loading and finite-rate cellular redistribution, rather than elastic stress relaxation or aggregate dissolution. If both effective-shear contributions and wall lift vanish on stopping the flow, this model supplies no remaining migration drive; stress removal alone does not imply spontaneous spreading of cells.

The noise response separates the stability of the inferred migration parameter from the accuracy of the reconstructed spatial fields (Fig.~\ref{fig:inv_beta_s}(q--s)). At $10\%$ of signal standard deviation, case-mean errors span 0.081\%--0.517\% for the lift exponent and 0.898\%--1.497\% for concentration. Between $1\%$ and $10\%$ noise, the mean velocity and concentration errors increase in every case, whereas exponent errors remain below $1\%$ in all realizations. Case 2 retains a mean exponent error close to its clean-data value of $0.524\%$; its nearly flat mean-error curve therefore coexists with increasing variation across realizations. The minimum--maximum bars quantify the spread among the five observation perturbations at fixed initialization; the field errors compare each reconstruction with clean ground truth. This assessment concerns additive, independent Gaussian noise in both observed fields with exact physical inputs; correlated imaging errors, uncertain forcing, and sensitivity to network initialization remain separate questions.

The shared inference structure couples a flow representation and a concentration representation through constitutive stresses and particle transport. Its application to another suspension requires stress, mobility, and any lift closures appropriate to that particle system; the numerical results reported here use the blood-flow closures. In this application, the framework describes RBC redistribution under confinement. Cell deformability enters through the wall-lift closure, and the inferred $\beta$ quantifies its effective wall-distance dependence at fixed lift amplitude and length convention. The model relates volume-averaged hematocrit to rheology without resolving individual cell shapes. For experimental reconstruction, the observation operator must also distinguish mixture velocity from RBC or plasma tracer velocities. This distinction is especially relevant to near-wall measurements, where the two phases need not move at the same speed~\cite{secomb2017microcirculation}.

The biomedical connection follows from the role of cellular organization in blood rheology. Our published MSBM study~\cite{castillosanchez2026} compared cell-free-layer thickness and the F\aa hr\ae us and F\aa hr\ae us--Lindqvist effects with experimental and direct numerical blood-flow results. Here that continuum description connects observed mixture motion to local hematocrit and particle stress, with matched numerical ground truth resolving the recovered fields throughout the domain. The resulting formulation links velocity-based flow characterization to estimates of the cell distribution and its mechanical contribution, using prescribed forcing, boundary information, and a phase-appropriate observation operator.

The reconstruction draws on velocity observations, prescribed forcing and constitutive information, and the known initial concentration in transient flow; concentration observations additionally constrain the inferred lift exponent. Extension to experimental reconstruction calls for phase-appropriate velocity observations and independent concentration measurements, together with tests of correlated noise and initialization sensitivity.

\section{Conclusions}
\label{sec:conclusions}
We have developed a coupled flow--particle neural representation for reconstructing hidden concentration and constitutive stress in blood flow. The formulation draws on suspension physics: concentration-dependent viscosity links particle organization to observed mixture motion, while particle-stress gradients and wall lift constrain redistribution. RBC-calibrated MSBM closures specialize this coupled description to blood. Across two channel heights and two discharge hematocrits, steady concentration errors range from $0.30\%$ to $5.28\%$ without local concentration data. Adding concentration observations enables sub-percent recovery of the wall-lift exponent in the clean and Gaussian-noise studies. Pressure-ramp and pulsatile reconstructions recover evolving hematocrit with aggregate errors of $2.34\%$ and $1.89\%$, respectively, from velocity observations and a known initial concentration.

The reconstructed stresses distinguish pressure-driven shear loading from compression within the suspended phase. In the blood-flow examples, startup generates interior compressive bands as cells segregate, and pulsatile forcing modulates these bands through changes in shear and finite-rate redistribution near the depleted-layer interfaces. Their gradients supply the particle-stress contribution to migration, connecting the inferred cellular distribution to the mechanics governing its evolution. The numerical channel studies demonstrate concentration reconstruction and, when both fields are observed, estimation of a lift exponent under fixed constitutive inputs. Constitutive stresses are calculated from the fitted fields.

\section*{Author contributions}
Z. Leonardo Liu conceived the study, developed the methodology and software, performed the simulations and validation, analysed the results, prepared the figures, wrote and revised the manuscript, and secured funding. Michael K. Davis III developed the software, performed the simulations and validation, and contributed to writing the manuscript. Hugo A. Castillo S\'{a}nchez contributed to the methodology, simulations, and writing of the manuscript. Xiaopo Cheng contributed to software development. Like Li contributed to writing the manuscript. Rekha R. Rao contributed to the methodology and writing of the manuscript and secured funding.

\section*{Acknowledgments}
This material is based upon work supported by the National Science Foundation (NSF) under Award No.\ 2501763 (PI: ZLL) and by the Laboratory Directed Research and Development (LDRD) program at Sandia National Laboratories (PI: RRR, University PI: ZLL). ZLL also acknowledges support from the Florida State University Council on Research and Creativity (FSU-CRC) through the First Year Assistant Professor (FYAP) Award.

The authors acknowledge computational resources and support provided by the Research Computing Center at Florida State University and through ACCESS allocation CHM240002, including Stampede3 at the Texas Advanced Computing Center. The Advanced Cyberinfrastructure Coordination Ecosystem: Services \& Support (ACCESS) program is funded by U.S.\ National Science Foundation grants 2138259, 2138286, 2138307, 2137603, and 2138296~\cite{boerner2023access}.

Sandia National Laboratories is a multimission laboratory managed and operated by National Technology \& Engineering Solutions of Sandia, LLC, a wholly owned subsidiary of Honeywell International Inc., for the U.S.\ Department of Energy's National Nuclear Security Administration under contract DE-NA0003525.

This paper describes objective technical results and analysis. Any subjective views or opinions that might be expressed in the paper do not necessarily represent the views of the U.S.\ Department of Energy or the United States Government.

\bibliographystyle{plainnat}
\bibliography{bibliography} %

\end{document}